\pdfoutput=1
\documentclass[sigplan,nonacm]{acmart}

\usepackage{xspace}
\usepackage[inline]{enumitem}
\newlist{inparaenum}{enumerate*}{1}
\setlist[inparaenum]{label=\emph{(\roman*)}}
\usepackage[acronym,shortcuts]{glossaries}
\usepackage[ruled,vlined,linesnumbered]{algorithm2e}
\usepackage{booktabs}
\usepackage{array}
\usepackage{listings}
\newcolumntype{L}[1]{>{\raggedright\arraybackslash}p{#1}}
\usepackage{xcolor}
\usepackage{tikz}
\usetikzlibrary{arrows.meta}
\usepackage{circledtext}
\ExplSyntaxOn
\cs_if_exist:NF \draw_linewidth:n
  { \cs_if_exist:NT \draw_set_linewidth:n { \cs_new_eq:NN \draw_linewidth:n \draw_set_linewidth:n } }
\cs_if_exist:NF \draw_dash_pattern:nn
  { \cs_if_exist:NT \draw_set_dash_pattern:nn
    { \cs_new_eq:NN \draw_dash_pattern:nn \draw_set_dash_pattern:nn } }
\ExplSyntaxOff
\circledtextset{resize=real,height=1.9ex,charshrink=0.65}

\definecolor{posBlueFill}{HTML}{D7E8FA}
\definecolor{posBlueLine}{HTML}{5B86C5}
\definecolor{posGreenFill}{HTML}{E4F4D7}
\definecolor{posGreenLine}{HTML}{2FA04A}
\definecolor{posRedFill}{HTML}{F7D9D9}
\definecolor{posRedLine}{HTML}{C85B5B}
\definecolor{posOrangeFill}{HTML}{FCE1C3}
\definecolor{posOrangeLine}{HTML}{D97918}

\tikzset{
  qshell figure/.style={
    x=1pt,
    y=-1pt,
    scale=0.90,
    transform shape,
    font=\fontsize{8.0}{8.8}\selectfont\sffamily,
    >=Latex,
    line cap=round,
    line join=round,
    box/.style={
      draw=black,
      line width=0.55pt,
      fill=white,
      inner sep=0pt,
      align=center,
    },
    roundbox/.style={box,rounded corners=2.0pt},
    bluebox/.style={
      box,
      fill=posBlueFill,
      draw=posBlueLine,
      line width=0.6pt,
    },
    blueRound/.style={
      roundbox,
      fill=posBlueFill,
      draw=posBlueLine,
      line width=0.6pt,
    },
    shellbox/.style={
      box,
      densely dotted,
      draw=black,
      line width=0.6pt,
      fill=white,
    },
    statebox/.style={
      box,
      densely dotted,
      fill=white,
      draw=black!55,
      line width=0.45pt,
    },
    service/.style={
      box,
      fill=posGreenFill,
      draw=posGreenLine,
      line width=0.5pt,
    },
    fallback/.style={
      box,
      fill=posOrangeFill,
      draw=posOrangeLine,
      line width=0.5pt,
    },
    badge/.style={
      draw=none,
      fill=none,
      inner sep=0pt,
      font=\fontsize{9.1}{9.1}\selectfont\sffamily,
    },
    package/.style={
      black,
      line width=0.65pt,
      densely dashed,
      -{Latex[length=3.2pt,width=2.8pt]},
    },
    control/.style={
      green!65!black,
      line width=0.8pt,
      -{Latex[length=3.6pt,width=3.0pt]},
    },
    provision/.style={
      magenta!85!black,
      line width=0.8pt,
      -{Latex[length=3.6pt,width=3.0pt]},
    },
    fast/.style={
      blue!95!black,
      line width=0.8pt,
      -{Latex[length=3.6pt,width=3.0pt]},
    },
    reference/.style={
      black,
      line width=0.6pt,
      densely dashed,
      -{Latex[length=3.0pt,width=2.6pt]},
    },
    tiny/.style={font=\fontsize{8.0}{8.8}\selectfont\sffamily},
    title/.style={font=\fontsize{9.1}{9.9}\selectfont\sffamily\bfseries},
  },
}

\newcommand{\qfigBadge}[4][]{%
  \node[badge,#1] at (#2,#3) {\circledtext{#4}};}

\newcommand{\qfigArrowLegendBox}[5][]{%
  \draw[densely dotted,line width=0.45pt,#1]
    (#2,#3) rectangle (#2+#4,#3+#5);}

\newcommand{\qfigLegendArrow}[6][]{%
  \draw[#4] (#2,#3) -- (#2+#5,#3);
  \node[anchor=west,tiny,#1] at (#2+#5+4,#3) {#6};}

\newcommand{\qfigArrowLegend}[6][]{%
  \qfigArrowLegendBox[#1]{#2}{#3}{#4}{#5}%
  #6}

\pgfkeys{
  /qfig/stacked boxes/.cd,
  count/.store in=\qfigStackCount,
  x offset/.store in=\qfigStackXOffset,
  y offset/.store in=\qfigStackYOffset,
  style/.code={\tikzset{qfig stacked boxes style/.style={#1}}},
  label style/.code={\tikzset{qfig stacked boxes label style/.style={#1}}},
}

\newcommand{\qfigStackedBoxes}[6][]{%
  \begingroup
  \pgfkeys{/qfig/stacked boxes/.cd,
    count=3,
    x offset=1.5,
    y offset=-1.5,
    style={box,fill=white},
    label style={align=center},
    #1}%
  \pgfmathtruncatemacro{\qfigStackLast}{\qfigStackCount}%
  \foreach \qfigStackIndex in {\qfigStackLast,...,1}{%
    \pgfmathsetmacro{\qfigStackX}{(\qfigStackIndex-1)*\qfigStackXOffset}%
    \pgfmathsetmacro{\qfigStackY}{(\qfigStackIndex-1)*\qfigStackYOffset}%
    \draw[qfig stacked boxes style]
      (#2+\qfigStackX,#3+\qfigStackY)
      rectangle (#2+#4+\qfigStackX,#3+#5+\qfigStackY);}%
  \node[qfig stacked boxes label style] at (#2+#4/2,#3+#5/2) {#6};%
  \endgroup}

\pgfkeys{
  /qfig/database/.cd,
  top height/.store in=\qfigDatabaseTopHeight,
  bottom bulge/.store in=\qfigDatabaseBottomBulge,
  fill style/.code={\tikzset{qfig database fill style/.style={#1}}},
  draw style/.code={\tikzset{qfig database draw style/.style={#1}}},
  label style/.code={\tikzset{qfig database label style/.style={#1}}},
  label y offset/.store in=\qfigDatabaseLabelYOffset,
}

\newcommand{\qfigDatabase}[6][]{%
  \begingroup
  \pgfkeys{/qfig/database/.cd,
    top height=5,
    bottom bulge=1.4,
    fill style={fill=white},
    draw style={line width=0.45pt},
    label style={align=center},
    label y offset=3,
    #1}%
  \path[qfig database fill style]
    (#2,#3+\qfigDatabaseTopHeight) -- (#2,#3+#5-\qfigDatabaseTopHeight)
    .. controls (#2+#4/4,#3+#5+\qfigDatabaseBottomBulge)
    and (#2+3*#4/4,#3+#5+\qfigDatabaseBottomBulge)
    .. (#2+#4,#3+#5-\qfigDatabaseTopHeight)
    -- (#2+#4,#3+\qfigDatabaseTopHeight)
    arc[start angle=0,end angle=180,x radius=#4/2,y radius=\qfigDatabaseTopHeight]
    -- cycle;
  \draw[qfig database draw style]
    (#2,#3+\qfigDatabaseTopHeight) -- (#2,#3+#5-\qfigDatabaseTopHeight);
  \draw[qfig database draw style]
    (#2+#4,#3+\qfigDatabaseTopHeight) -- (#2+#4,#3+#5-\qfigDatabaseTopHeight);
  \draw[qfig database draw style]
    (#2,#3+#5-\qfigDatabaseTopHeight)
    .. controls (#2+#4/4,#3+#5+\qfigDatabaseBottomBulge)
    and (#2+3*#4/4,#3+#5+\qfigDatabaseBottomBulge)
    .. (#2+#4,#3+#5-\qfigDatabaseTopHeight);
  \draw[qfig database draw style,qfig database fill style]
    (#2+#4/2,#3+\qfigDatabaseTopHeight)
    ellipse[x radius=#4/2,y radius=\qfigDatabaseTopHeight];
  \node[qfig database label style] at (#2+#4/2,#3+#5/2+\qfigDatabaseLabelYOffset)
    {#6};%
  \endgroup}

\newcommand{\qfigCylinder}[5]{%
  \qfigDatabase{#1}{#2}{#3}{#4}{#5}}

\newcommand{\qfigRingBuffer}[3]{%
  \begin{scope}[shift={(#1,#2)}]
    \pgfmathsetmacro{\qfigRingInner}{0.62*#3}
    \fill[white] (0,0) circle[radius=\qfigRingInner];
    \foreach \qfigRingCell in {0,...,7}{%
      \pgfmathsetmacro{\qfigRingStart}{45*\qfigRingCell}
      \pgfmathsetmacro{\qfigRingEnd}{45*(\qfigRingCell+1)}
      \ifnum\qfigRingCell<3
        \def\qfigRingFill{blue!45}
      \else
        \def\qfigRingFill{black!6}
      \fi
      \path[draw=black!70,line width=0.45pt,fill=\qfigRingFill]
        (\qfigRingStart:#3)
        arc[start angle=\qfigRingStart,end angle=\qfigRingEnd,radius=#3]
        -- (\qfigRingEnd:\qfigRingInner)
        arc[start angle=\qfigRingEnd,end angle=\qfigRingStart,radius=\qfigRingInner]
        -- cycle;
    }
  \end{scope}%
}

\pgfkeys{
  /qfig/people icon/.cd,
  scale/.store in=\qfigPeopleScale,
  fill/.store in=\qfigPeopleFill,
  style/.code={\tikzset{qfig people icon style/.style={#1}}},
}

\newcommand{\qfigPeopleIcon}[3][]{%
  \begingroup
  \pgfkeys{/qfig/people icon/.cd,
    scale=1,
    fill=black,
    style={},
    #1}%
  \begin{scope}[shift={(#2,#3)},scale=\qfigPeopleScale]
    \path[fill=\qfigPeopleFill,qfig people icon style] (14,23) circle[radius=4];
    \path[fill=\qfigPeopleFill,qfig people icon style] (30,23) circle[radius=4];
    \path[fill=\qfigPeopleFill,qfig people icon style] (22,19) circle[radius=4.3];
    \path[fill=\qfigPeopleFill,qfig people icon style] (7,38)
      .. controls (7,31) and (10,27) .. (16,27)
      .. controls (19,29) and (19,35) .. (18,38)
      -- cycle;
    \path[fill=\qfigPeopleFill,qfig people icon style] (26,38)
      .. controls (25,35) and (25,29) .. (28,27)
      .. controls (34,27) and (37,31) .. (37,38)
      -- cycle;
    \path[fill=\qfigPeopleFill,qfig people icon style] (12,42)
      .. controls (12,32) and (15,23) .. (22,23)
      .. controls (29,23) and (32,32) .. (32,42)
      -- cycle;
  \end{scope}%
  \endgroup}

\newcommand{\qfigUsersIcon}[2]{%
  \qfigPeopleIcon{#1}{#2}}

\newcommand{\qfigCircuitIcon}[3][1]{%
  \begin{scope}[shift={(#2,#3)},scale=#1]
    \draw[line width=0.5pt] (0,4) -- (40,4);
    \draw[line width=0.5pt] (0,13) -- (40,13);
    \draw[line width=0.5pt] (0,22) -- (40,22);
    \draw[line width=0.5pt,fill=white] (6,0) rectangle (14,8);
    \fill (22,13) circle[radius=1.4];
    \draw[line width=0.5pt] (22,13) -- (22,4);
    \draw[line width=0.5pt,fill=white] (22,4) circle[radius=2.6];
    \draw[line width=0.5pt] (22,1.4) -- (22,6.6) (19.4,4) -- (24.6,4);
    \draw[line width=0.5pt,fill=white] (28,17) rectangle (38,27);
    \draw[line width=0.5pt] (30,24.5) arc[start angle=180,end angle=360,radius=3];
    \draw[line width=0.5pt,-{Latex[length=0.9pt,width=0.8pt]}]
      (33,24.5) -- (35.6,21.3);
  \end{scope}}

\newcommand{\qfigChipIcon}[3][1]{%
  \begin{scope}[shift={(#2,#3)},scale=#1,line width=0.5pt]
    \foreach \p in {3,8,13}{
      \draw (\p,0) -- (\p,-3) (\p,16) -- (\p,19);
      \draw (0,\p) -- (-3,\p) (16,\p) -- (19,\p);}
    \draw[fill=white] (0,0) rectangle (16,16);
    \fill (8,8) circle[radius=1.2];
    \draw[line width=0.4pt] (8,8) ellipse[x radius=5.0,y radius=1.9];
    \draw[line width=0.4pt,rotate around={60:(8,8)}]
      (8,8) ellipse[x radius=5.0,y radius=1.9];
    \draw[line width=0.4pt,rotate around={-60:(8,8)}]
      (8,8) ellipse[x radius=5.0,y radius=1.9];
  \end{scope}}

\definecolor{codegreen}{rgb}{0,0.6,0}
\definecolor{impactyes}{HTML}{5F8F5F}
\definecolor{impactno}{HTML}{A65F5F}
\newcommand{\yesimpact}{\textcolor{impactyes}{yes}}
\newcommand{\noimpact}{\textcolor{impactno}{no}}

\usepackage[small,compact,noindentafter]{titlesec} 
\usepackage[compact]{titlesec}
\titlespacing\section{0pt}{6pt plus 2pt minus 2pt}{2pt plus 2pt minus 2pt}
\titlespacing\subsection{0pt}{4pt plus 2pt minus 2pt}{2pt plus 1pt minus 1pt}
\titlespacing{\paragraph}{0pt}{2pt plus 0pt minus 1pt}{1.0ex}

\usepackage[subtle,margins=normal]{savetrees}

\usepackage{setspace}

\makeatletter
\@ifclassloaded{acmart}{%
  \let\ACM@origsection\section
  \let\ACM@origsubsection\subsection
  \let\ACM@origsubsubsection\subsubsection
  \let\ACM@origparagraph\paragraph
  \let\ACM@origbaselinestretch\baselinestretch
}{}
\makeatother

\expandafter\def\expandafter\normalsize\expandafter{%
    \normalsize%
    \setlength\abovedisplayskip{2pt}%
    \setlength\belowdisplayskip{3pt}%
}

\title{QShell: An FPGA Shell for Quantum Error Correction}

\author{Theofilos Augoustis}
\affiliation{\institution{Technical University of Munich}\city{Munich}\country{Germany}}
\email{theofilos.augoustis@tum.de}
\author{Peter Wegmann}
\affiliation{\institution{Technical University of Munich}\city{Munich}\country{Germany}}
\email{peter.wegmann@tum.de}
\author{Anubhav Panda}
\affiliation{\institution{Technical University of Munich}\city{Munich}\country{Germany}}
\email{anubhav.panda@tum.de}
\author{Emmanouil Giortamis}
\affiliation{\institution{Technical University of Munich}\city{Munich}\country{Germany}}
\email{emmanouil.giortamis@tum.de}
\author{Pramod Bhatotia}
\affiliation{\institution{Technical University of Munich}\city{Munich}\country{Germany}}
\email{pramod.bhatotia@tum.de}

\acmConference[ASPLOS'27]{ACM Conference}{April 11-15, 2027}{Heraklion, Crete, Greece}
\acmYear{2027}
\copyrightyear{2027}

\setcopyright{none}
\newcommand{\projname}{\textsc{QShell}\xspace}
\newcommand{\system}{\projname}

\newacronym{qec}{QEC}{Quantum Error Correction}
\newacronym{ftqc}{FTQC}{Fault-Tolerant Quantum Computing}
\newacronym{fpga}{FPGA}{Field-Programmable Gate Array}
\newacronym{mwpm}{MWPM}{Minimum-Weight Perfect Matching}
\newacronym{qldpc}{qLDPC}{Quantum Low-Density Parity-Check}
\newacronym{pr}{PR}{Partial Reconfiguration}
\newacronym{vfpga}{vFPGA}{Virtual FPGA}

\newcommand{\distance}[1]{\ensuremath{d{=}#1}}
\newcommand{\myparagraph}[1]{\vspace{1pt plus 0.5pt minus 0.5pt}\noindent{\bf {#1}.}}
\newcommand{\myidea}{\noindent{\bf Key idea.}}

\usepackage{tcolorbox}
\definecolor{takeawayblue}{HTML}{EAF2FB}
\definecolor{takeawayborder}{HTML}{4A90D9}
\newcommand{\takeaway}[1]{%
  \begin{tcolorbox}[colback=takeawayblue,colframe=takeawayborder,
    boxrule=0.4pt,arc=0pt,boxsep=1pt,left=3pt,right=3pt,top=1pt,bottom=1pt,
    before skip=3pt,after skip=1pt]
  #1
  \end{tcolorbox}%
}

\usepackage{tcolorbox}
\tcbuselibrary{skins}
\definecolor{lightblue}{HTML}{eeeeff}

\begin{document}
\raggedbottom

\begin{abstract}
\noindent
Fault-Tolerant Quantum Computing (FTQC) relies on repeated quantum measurements that produce a
continuous syndrome stream, which classical decoders must process fast enough to avoid backlog.
Dedicating an FPGA to each decoder fixes resource allocation while demand changes across program
phases, code distances, and decoder families, leaving resources underutilized and unable to adapt to
changing workloads.

We propose \system{}, an FPGA shell co-designed with a host control plane and programming
interface that connects decoding requirements to hardware execution through \emph{virtual decoders}
realized as \emph{decoder services}. Each service wraps a decoder implementation with a common
interface and a contract describing its capabilities and timing characteristics, allowing operators
to allocate and share resources independently of FPGA bitstreams. The control plane selects compatible services
and schedules workloads dynamically, while the shell schedules decoder access, routes syndromes to
decoders and tracks corrections in a Pauli frame, implementing a syndrome fast path without any host
intervention.

We evaluate \system{} with Helios and MicroBlossom, representing clustering and matching decoders,
on U280 and V80 FPGAs using implementation reports, RTL simulation, and resource-based models. The
capacity model fits ten Helios services within 50.9\% of V80 LUT resources, increasing the number of
decoders supported without adding FPGA hardware. Sharing requires modest additional hardware, the
shell and adapters costing approximately 1.8 percentage points of V80 LUT capacity for both decoder
families. For Helios \distance{9}, we measure only 44~ns of adapter overhead, approximately 3\% of
native decoding and interface latency.
\end{abstract}

\maketitle

\section{Introduction}
\label{sec:introduction}
\looseness=-1
Quantum computers promise large speedups for problems in chemistry, cryptography, and optimization,
but useful computation requires error rates well below what today's physical qubits achieve.
\acrfull{ftqc} addresses this through \acrfull{qec}, which encodes one \emph{logical} qubit using
multiple \emph{physical} qubits and repeatedly measures parity checks that reveal errors without
measuring the encoded logical state, producing a stream of \emph{syndromes}~\cite{shor_1995, terhal2015quantum,
Roffe_2019}. A classical \emph{decoder} processes this stream, producing corrections used
to interpret measurements and determine subsequent quantum operations~\cite{decoding_2023}.

\looseness=-1
On superconducting hardware, measurement rounds repeat approximately every microsecond~\cite{google2023suppressing, google2025below}, requiring sufficient
decoding \emph{throughput} to prevent an increasing backlog of unprocessed syndromes \cite{terhal2015quantum}. Corrections are
usually tracked in a classical \emph{Pauli frame}, allowing decoding to lag behind measurement
when later operations do not immediately depend on its result. Operations that require a decoded
outcome impose an additional \emph{latency} requirement, because the controller must receive the
relevant correction before executing the dependent operation~\cite{litinski_game_2019,
caune2024demonstrating}. The classical system must therefore sustain the incoming syndrome rate
while meeting the response deadlines imposed by quantum control.

\looseness=-1
FPGA implementations support real-time decoding using Union-Find~\cite{union_finding, actis, liyanage_scalable_2023},
exact \acrshort{mwpm}~\cite{microblossom, fusion_blossom}, and message passing for \acrfull{qldpc}
codes~\cite{relaybp,maurer_real-time_2025}, while networked systems extend decoding across multiple
FPGAs~\cite{liyanage_network-integrated_2025}. Managing these implementations together requires
adapting their resource allocation as demand changes during computation.

Logical qubits may use different codes and distances~\cite{stein_hetec_2025,fowler_surface_2012},
each requiring a suitable decoder and sufficient processing capacity \cite{decoder_bench}. Windowed
decoding further divides syndrome history among concurrent decoders~\cite{skoric2023parallel}, while
predecoding and alternative decoder algorithms offer different accuracy and latency
tradeoffs~\cite{smith2023predecoder,promatch, nvidia_ising}. Demand can vary by orders of magnitude
between program phases~\cite{maurya_managing_2026}, so provisioning for peak demand leaves resources
unused during quiet periods, while provisioning for average demand risks backlog during bursts
\cite{maurya_managing_2026}.

\begin{figure}[t]
    \centering
    \includegraphics[width=\columnwidth]{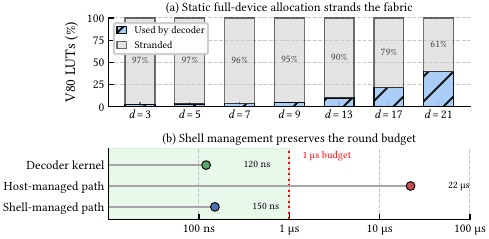}
    \caption{Phenomenological-noise measurements from our Coyote port of Helios. Static allocation strands up to 97\%
    of V80 fabric, and the host-managed path exceeds the 1~$\mu$s budget by over an order of
    magnitude, while the shell-managed path stays inside it.}
    \label{fig:motivation-gap}
\end{figure}

Static FPGA deployment couples the decoder implementation, code distance, target device, and
stream interfaces in a compiled image, limiting how operators can adapt resource allocation.
\autoref{fig:motivation-gap} illustrates the resource requirements of a static Helios decoder
configured for phenomenological noise and deployed using Coyote~\cite{coyote,liyanage_scalable_2023},
where a decoder compiled for \distance{3} occupies
2.82\% of V80 LUTs, while the same decoder at \distance{21} occupies fourteen times more.
Dedicating a device to the smaller instance leaves 97\% of its LUT resources unused, making
whole-device allocation costly as the number of logical qubits grows~\cite{gidney_how_2025}.
Deploying another decoder either requires a compatible image and configured syndrome and correction
paths or hours of compilation when the required image is unavailable.
These deployment choices should be handled by a control plane, allowing users to request a \emph{virtual
decoder} with the required functionality and timing.

\looseness=-1
Controllers continuously produce syndrome measurement rounds as logical qubits remain active, so resource
management must preserve the decoding paths already serving them. Host mediation is too slow for
a 1~$\mu$s response budget, with a measured round trip of roughly 22~$\mu$s
(\autoref{fig:motivation-gap}) that includes PCIe descriptor and doorbell transactions, driver
processing, and host scheduling. The host must therefore prepare assignments before streams use
them, while hardware processes individual records and the host continues managing resources.

Selecting decoder implementations, allocating FPGA resources, and scheduling their use across
workloads therefore fall to the control plane, with four requirements imposed by QEC.
\emph{Decoder heterogeneity} requires a common interface across decoder families, codes, and distances,
while \emph{resource efficiency} requires services to share FPGA capacity as demand changes.
\emph{Deadline guarantees} require scheduling decisions to account for the time available for
decoding and communication, supported by \emph{fast-path communication} that carries syndrome
and correction records without host intervention.

\looseness=-1
While static deployments offer a fixed, device-local decoding path, they severely restrict resource sharing and
workload-driven placement. Generic FPGA shells such as Coyote~\cite{coyote,coyote_v2} provide
region management and partial reconfiguration, but require decoder-specific information
to determine whether an implementation accepts a workload's syndrome format and whether the
resulting path meets its deadline.
\takeaway{\textbf{Research question.} \emph{Which abstractions does an FPGA shell
need for real-time quantum error correction, and how do microsecond deadlines shape their design?}}

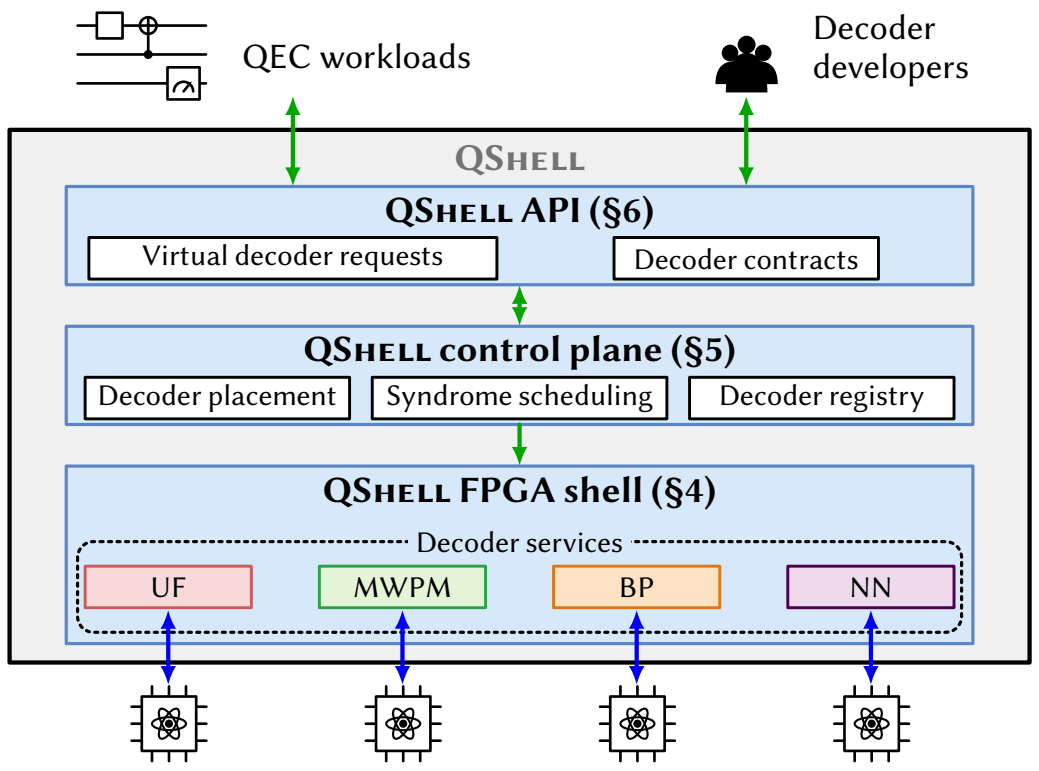
\begin{figure}[t]
    \centering
    \begin{tikzpicture}[
  qshell figure,
  scale=0.79,
  font=\fontsize{9.5}{10.3}\selectfont\sffamily,
  tiny/.style={font=\fontsize{8.0}{8.8}\selectfont\sffamily},
  comp/.style={bluebox,minimum width=240,minimum height=26},
  compname/.style={font=\fontsize{9.9}{10.7}\selectfont\sffamily\bfseries},
  chip/.style={box,fill=white,minimum width=70,minimum height=11,
    font=\fontsize{8.0}{8.8}\selectfont\sffamily},
  svc/.style={box,minimum width=44,minimum height=11,
    font=\fontsize{8.0}{8.8}\selectfont\sffamily},
  bidir/.style={{Latex[length=3.6pt,width=3.0pt]}-{Latex[length=3.6pt,width=3.0pt]}},
]

\qfigCircuitIcon[0.85]{80}{-2}
\node[anchor=west] at (120,10) {QEC workloads};
\qfigPeopleIcon[scale=0.55]{245}{-4}
\node[anchor=west,align=left] at (271,8) {Decoder\\developers};

\draw[box,fill=black!6,line width=0.8pt] (62,29) rectangle (332,170);
\node[font=\fontsize{10.1}{10.9}\selectfont\sffamily\bfseries,text=black!55]
  at (197,37) {\system{}};

\node[comp] (api) at (197,57) {};
\node[compname] at (197,51) {\system{} API (\S\ref{sec:design-api})};
\node[chip,minimum width=108] at (137,63) {Virtual decoder requests};
\node[chip] at (257,63) {Decoder contracts};

\node[comp] (os) at (197,94) {};
\node[compname] at (197,88) {\system{} control plane (\S\ref{sec:design-rt-os})};
\node[chip] at (117,100) {Decoder placement};
\node[chip,minimum width=78] at (197,100) {Syndrome scheduling};
\node[chip] at (277,100) {Decoder registry};

\node[comp,minimum height=47] (shell) at (197,141.5) {};
\node[compname] at (197,125) {\system{} FPGA shell (\S\ref{sec:design-fpga-shell})};
\draw[densely dotted,rounded corners=3pt,line width=0.6pt] (80,138) rectangle (314,162);
\node[tiny,fill=posBlueFill,inner sep=2pt] at (197,138) {Decoder services};
\node[svc,fill=posRedFill,draw=posRedLine] at (104,150) {UF};
\node[svc,fill=posGreenFill,draw=posGreenLine] at (166,150) {MWPM};
\node[svc,fill=posOrangeFill,draw=posOrangeLine] at (228,150) {BP};
\node[svc,fill=violet!14,draw=violet!60!black] at (290,150) {NN};

\draw[control,bidir] (137,20) -- (137,44);
\draw[control,bidir] (257,20) -- (257,44);
\draw[control,bidir] (197,70) -- (197,81);
\draw[control] (197,107) -- (197,118);

\draw[fast,bidir] (104,156) -- (104,176);
\draw[fast,bidir] (166,156) -- (166,176);
\draw[fast,bidir] (228,156) -- (228,176);
\draw[fast,bidir] (290,156) -- (290,176);
\qfigChipIcon[0.9]{97}{179}
\qfigChipIcon[0.9]{159}{179}
\qfigChipIcon[0.9]{221}{179}
\qfigChipIcon[0.9]{283}{179}

\end{tikzpicture}
    \caption{\system{} consists of an API, a host control plane and an FPGA shell. The control plane decides
    at management time, and the shell enforces bounded QEC paths at round time.}
    \label{fig:qshell-intro}
\end{figure}

\looseness=-1
FTQC workloads require decoders suited to their QEC code that return corrections in time for
dependent operations, yet current systems tie these requirements to specific hardware implementations
that users must deploy and manage manually. As such, we represent a workload's decoding needs and
timing requirements as a \emph{virtual decoder}, which can be realized by different hardware
implementations. Realizing this abstraction requires a system that uses dedicated decoder hardware
to meet workload decoding needs, guaranteeing timing while sharing resources efficiently
among logical qubits.

\looseness=-1
We propose \textbf{\system{}}, an FPGA shell co-designed with a host control plane that realizes
virtual decoders through \emph{decoder services} (\autoref{fig:qshell-intro}). Each service wraps
a decoder implementation with a standard interface and a contract describing its capabilities and
timing, giving the control plane a common unit to allocate across workloads. The control plane selects among running
services and available images, checking compatibility and timing before assigning additional
syndrome streams, while the shell routes and schedules their records. The shell preserves input
ownership across supported decoder changes and keeps the Pauli frame resident, so earlier
corrections remain available to interpret subsequent measurements.

We implement \system{} on Xilinx U280 and V80 FPGAs using Helios \cite{liyanage_scalable_2023} and MicroBlossom \cite{microblossom} as representatives
of clustering and matching decoders, covering FPGA-only and hybrid execution. Our evaluation shows
capacity for ten circuit-level \distance{9} Helios services using 50.9\% of V80 LUTs, including the shared shell and slot
reservations. During decoding, the service adapter adds 44~ns, approximately 3\% of native decoding and interface latency.

\myparagraph{Contributions} Our contributions include the following.
\begin{enumerate}[label=(\arabic*),leftmargin=15pt,itemsep=0pt,topsep=1pt]
    \item \looseness=-1 \textbf{The decoder abstraction.} We introduce virtual decoders to support
            diverse decoder families, given their different resource requirements and runtime
            characteristics, abstracting over their specific hardware realization ($\S$\ref{sec:design}).
    \item \textbf{The \system{} system.} We co-design an FPGA shell and a host control plane that
            supports decoding multiple logical qubits on the same hardware by sharing FPGA space and decoding time among decoders
            and their workloads. The control plane schedules this sharing within QEC timing
            requirements, which the shell enforces during execution ($\S$\ref{sec:design-rt-os}).
    \item \looseness=-1 \textbf{Programming model and interfaces.} We define a programming model for
            wrapping decoders as services with explicit timing contracts and an API that lets
            workloads request decoding and operators manage FPGA resources independently of
            decoder implementations ($\S$\ref{sec:design-api}). 
\end{enumerate}

\section{Background and Motivation}
\subsection{Real-Time Quantum Error Correction (QEC)}\label{sec:bg-qec}

    \myparagraph{Encoding and code distance}
        State-of-the-art two-qubit gates fail at rates near $10^{-3}$, while useful applications require
        logical error rates of $10^{-10}$ or below~\cite{gidney_how_2025,Beverland_2022}. \acrshort{qec}
        provides greater reliability by encoding \emph{logical} qubits using multiple \emph{physical} qubits
        and repeatedly measuring \emph{stabilizers}, multi-qubit parity checks that expose errors without
        collapsing the encoded logical state~\cite{shor_1995,terhal2015quantum,Roffe_2019}. Its protection
        strength is governed by the \emph{code distance} $d$, capable of correcting up to
        $\lfloor (d{-}1)/2 \rfloor$ physical-qubit errors. A rotated surface-code patch uses $d^2$ data
        qubits and $d^2{-}1$ stabilizers per logical qubit~\cite{fowler_surface_2012}, thus increasing $d$
        also increases the required classical measurement and decoding resources.
        (\autoref{fig:motivation-gap}).
        we write \emph{Helios \distance{21}} for Helios~\cite{liyanage_scalable_2023} compiled for
        \distance{21}.

    \myparagraph{The QEC round}
        Encoding must be combined with repeated measurements to detect errors that arise.
        A \emph{QEC round} measures every stabilizer of a code block, producing a
        classical bitstring called the \emph{syndrome}. Comparing outcomes from rounds $n$ and $n{-}1$
        identifies \emph{detection events}, where a stabilizer's value changed, signaling a data
        or measurement error. While a logical qubit remains used, a continuous syndrome stream requiring decoding is produced ~\cite{decoding_2023,Roffe_2019}.

    \myparagraph{Throughput and latency}
        The round rate imposes two distinct classical requirements, with \emph{throughput} determining
        whether decoding keeps pace with incoming syndromes and \emph{latency}, determining when the
        results become available. Sustained throughput below the arrival rate accumulates a backlog of syndromes,
        stalling operations that require their results~\cite{terhal2015quantum,
        decoding_2023}.
        On superconducting hardware, measurement rounds repeat roughly every $1\mu$s~\cite{google2023suppressing, google2025below}, so a decoder must sustain $d$ syndrome rounds within a decoding budget of $d\mu$s.

    \myparagraph{Pauli frame tracking}
        Decoding solutions can be tracked in a \emph{Pauli frame}, a classical record tracking Pauli gates in software rather than physically applying gates~\cite{decoding_2023}. Non-Clifford operations instead require control decision, so the decoding result must reach the controller before that operation proceeds~\cite{litinski_game_2019,caune2024demonstrating, decoding_2023}, motivating \system{}'s correction-return path ($\S$\ref{sec:design-fpga-shell}).

    \myparagraph{Code and decoder heterogeneity}
        Heterogeneous fault-tolerant computers can support several code families simultaneously~\cite{stein_hetec_2025}, with different codes requiring different decoders, since each carries distinct protection and processing requirements \cite{eccentric_bench}. The surface code relies on geometrically regular decoding, while more general \acrshort{qldpc} codes (e.g., BB \cite{bravyi2024gross} or Gross codes \cite{tour_de_gross}) pose a denser decoding problem~\cite{bravyi2024gross}. Even within a single code, different decoders vary in accuracy, resource requirements, and decoding latency, so a system must support replacing decoders across families.

\subsection{FPGAs and Shells}\label{sec:bg-fpga}

    \myparagraph{Bitstreams and partial reconfiguration}
        For decoders running on an FPGA, deployment presents two limitations. First, synthesis and place-and-route
        take hours to produce a \emph{bitstream}~\cite{amd_vitis, branchini_hitchhikers_2023}, so every
        image a device may run must be compiled offline. Second, a static full-device deployment fixes the
        decoder and prevents spare fabric from being reassigned at runtime. \ac{pr} addresses only the
        second limitation, dividing the FPGA into differently sized, independently programmable
        \emph{regions}~\cite{pr_survey} that can be swapped while the rest of the device keeps running, at
        a cost that scales with the region's logic and stays orders of magnitude below a full-device
        reprogram. Each \ac{pr} bitstream still targets a fixed region, so flexible
        placement requires compiling each decoder for every eligible region.

    \myparagraph{Shells}
        FPGA \emph{shells} provide shared services and standard interfaces for accelerator images,
        allowing multiple implementations to run on the same device~\cite{amorphos,coyote,coyote_v2}.
        Systems such as Coyote expose \acs{pr} regions as abstract \ac{vfpga} resources, enabling
        independent deployment through a common interface. Managing QEC decoders also requires checking
        syndrome-format compatibility and the timing of the complete decoding path, which generic region
        management alone does not establish.

    \myparagraph{Device heterogeneity}
        Modern FPGAs differ in reconfigurable resources, such as LUTs and memory, and in dedicated blocks,
        such as hard Arm cores. These differences constrain \acs{qec} decoder placement because larger
        code distances require devices with sufficient resources~\cite{liyanage_scalable_2023}, while
        decoders that split work between programmable logic and software benefit from an on-device
        processor~\cite{microblossom}. The two Alveo cards we use~\cite{amd_u280,amd_v80} differ in both
        resource capacity and onboard processing, as detailed in App.~$\S$\ref{app:devices}.

\subsection{Problem Statement}\label{sec:bg-problem}

    Real-time QEC requires operators to match changing decoder demand to available FPGA resources
    while meeting controller deadlines~\cite{maurya_managing_2026}. Partial reconfiguration allows
    several implementations to share a device, but placing a compatible bitstream alone does not
    establish whether its decoder can process a given syndrome stream within the required time.

    Operators therefore need to manage decoder services with explicit capabilities and timing
    requirements, allowing the host to select suitable implementations and determine when their capacity
    can be shared. The measured $22\,\mu$s host path excludes per-record host involvement under a
    $1\,\mu$s decoding budget, so the host must check assignments before streams use them while the
    shell handles routing and scheduling during execution.

    \myparagraph{Scope}
        \system{} provides this local decoder-management layer, allowing higher-level quantum software to
        request decoding without managing FPGA placement or stream wiring. Higher layers of the quantum computing stack remain responsible
        for scheduling logical operations,
        while the surrounding platform prepares decoder inputs from controller measurements.

\section{Overview}
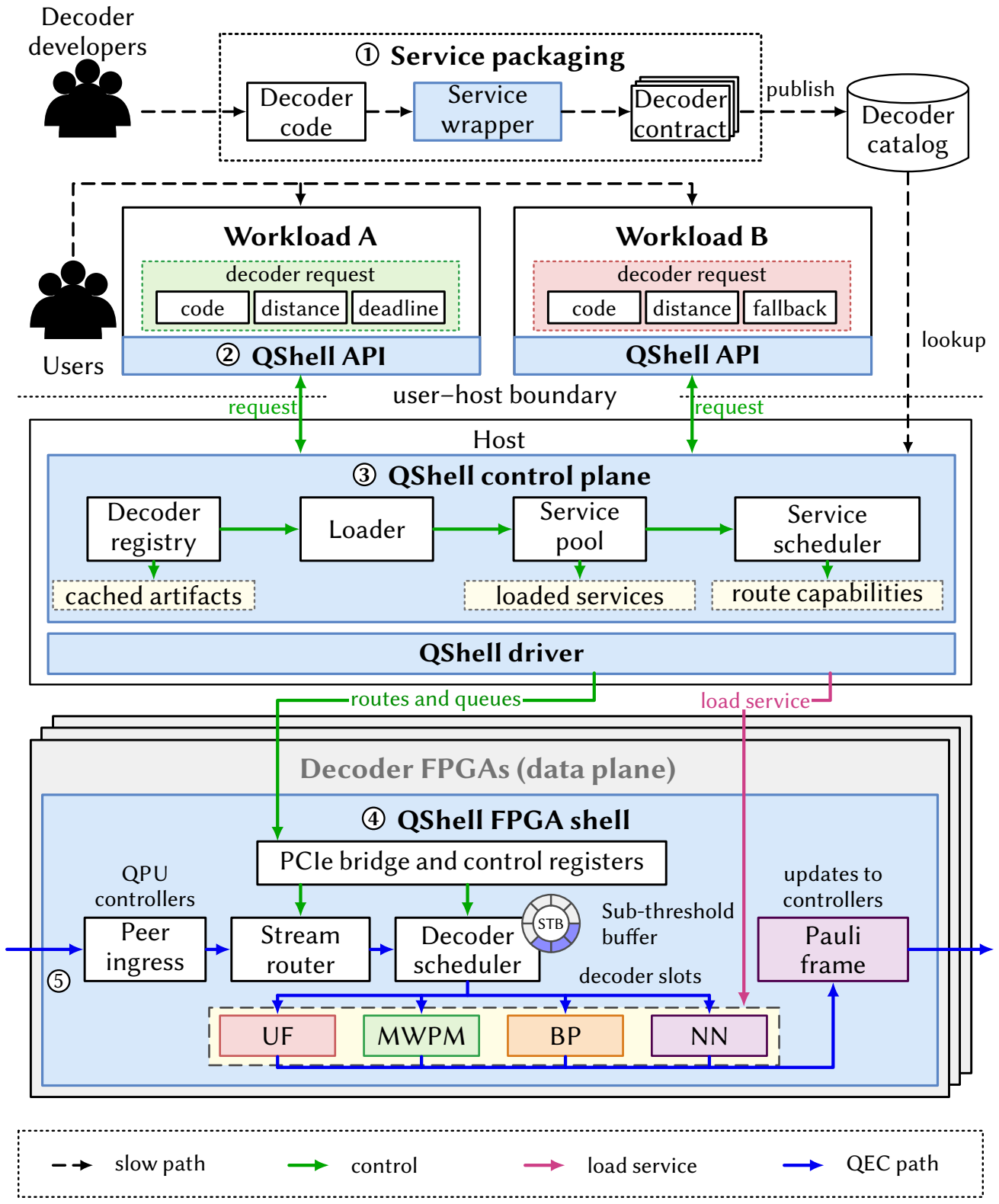
\begin{figure}[t]
    \centering
    \begin{tikzpicture}[
  qshell figure,
  scale=0.79,
  font=\fontsize{9.5}{10.3}\selectfont\sffamily,
  tiny/.style={font=\fontsize{8.0}{8.8}\selectfont\sffamily},
  smalltitle/.style={font=\fontsize{9.9}{10.7}\selectfont\sffamily\bfseries},
  lane/.style={draw=black,line width=0.55pt,fill=white},
  module/.style={box,fill=white,minimum width=46,minimum height=22},
  api/.style={bluebox,minimum height=13,font=\fontsize{9.6}{10.4}\selectfont\sffamily\bfseries},
  chip/.style={box,fill=white,minimum width=32,minimum height=11,
    font=\fontsize{8.0}{8.8}\selectfont\sffamily},
  hwmodule/.style={box,fill=white,minimum width=45,minimum height=19},
  slot/.style={box,densely dashed,draw=black!70,line width=0.5pt,fill=yellow!12},
  bidir/.style={{Latex[length=3.6pt,width=3.0pt]}-{Latex[length=3.6pt,width=3.0pt]}},
]

\node[align=center] at (24,8) {Decoder\\developers};
\qfigUsersIcon{2}{2}

\begin{scope}[shift={(0,-5)}]
\draw[densely dotted,line width=0.55pt] (70,13) rectangle (258,57);
\node[smalltitle,inner sep=1pt] at (164,21)
  {\circledtext{1}\hspace{4pt}Service packaging};
\node[box,minimum width=41,minimum height=20] (code) at (100,40) {Decoder\\code};
\node[bluebox,minimum width=51,minimum height=20] (wrap) at (163,40) {Service\\wrapper};
\qfigStackedBoxes{213}{31}{34}{19}{Decoder\\contract}
\draw[package] (43,40) -- (code.west);
\draw[package] (code.east) -- (wrap.west);
\draw[package] (wrap.east) -- (213,40);
\end{scope}

\qfigCylinder{288}{22}{42}{34}{Decoder\\catalog}
\draw[package] (251,35) -- node[above,tiny,pos=.56]{publish} (288,35);

\qfigUsersIcon{-3}{72}
\node at (19,123) {Users};
\draw[package] (19,85) -- (19,60) -- (234,60) -- (234,68);
\draw[package] (98,60) -- (98,68);

\node[box,minimum width=124,minimum height=58,anchor=north west] (workA) at (36,68) {};
\node[smalltitle] at (98,78) {Workload A};
\node[statebox,minimum width=110,minimum height=24,fill=posGreenFill,draw=posGreenLine] at (98,99) {};
\node[tiny] at (98,92) {decoder request};
\node[chip] at (64,103) {code};
\node[chip] at (98,103) {distance};
\node[chip] at (132,103) {deadline};
\node[api,minimum width=124,anchor=north west] (apiA) at (36,113)
  {\circledtext{2}\hspace{4pt}QShell API};

\node[box,minimum width=124,minimum height=58,anchor=north west] (workB) at (172,68) {};
\node[smalltitle] at (234,78) {Workload B};
\node[statebox,minimum width=110,minimum height=24,fill=posRedFill,draw=posRedLine] at (234,99) {};
\node[tiny] at (234,92) {decoder request};
\node[chip] at (200,103) {code};
\node[chip] at (234,103) {distance};
\node[chip] at (268,103) {fallback};
\node[api,minimum width=124,anchor=north west] (apiB) at (172,113) {QShell API};

\draw[densely dotted,line width=0.45pt] (0,134) -- (108,134);
\node[fill=white,inner sep=1pt] at (169,134) {user--host boundary};
\draw[densely dotted,line width=0.45pt] (230,134) -- (335,134);

\draw[line width=0.45pt,fill=white] (4,142) rectangle (331,234);
\node[anchor=north] at (167,142) {Host};

\node[bluebox,minimum width=315,minimum height=58,anchor=north west] (os) at (10,154) {};
\node[smalltitle] at (168,162) {\circledtext{3}\hspace{4pt}QShell control plane};

\node[module] (reg) at (47,180) {Decoder\\registry};
\node[module] (prov) at (121,180) {Loader};
\node[module] (mgr) at (195,180) {Service\\pool};
\node[module,minimum width=64] (adm) at (281,180) {Service\\scheduler};
\draw[control] (reg.east) -- (prov.west);
\draw[control] (prov.east) -- (mgr.west);
\draw[control] (mgr.east) -- (adm.west);

\node[statebox,minimum width=70,minimum height=10,fill=yellow!9] (manifests) at (47,203) {cached artifacts};
\node[statebox,minimum width=80,minimum height=10,fill=yellow!9] (loaded) at (195,203) {loaded services};
\node[statebox,minimum width=80,minimum height=10,fill=yellow!9] (bindings) at (281,203) {route capabilities};
\draw[control] (reg.south) -- (manifests.north);
\draw[control] (mgr.south) -- (loaded.north);
\draw[control] (adm.south) -- (bindings.north);

\draw[control,bidir] (98,126) -- node[left,tiny,pos=.45,fill=none,inner sep=0.4pt] {request} (98,154);
\draw[control,bidir] (234,126) -- node[right,tiny,pos=.45,fill=none,inner sep=0.4pt] {request} (234,154);
\draw[reference] (309,56) -- node[right=4pt,tiny,pos=.60,fill=white,inner sep=0.4pt] {lookup} (309,154);

\node[bluebox,minimum width=315,minimum height=14,anchor=north west,
  font=\fontsize{9.5}{10.3}\selectfont\sffamily\bfseries] at (10,216)
  {QShell driver};

\begin{scope}[shift={(0,2)}]
\draw[box,fill=black!6] (12,243) rectangle (331,367);
\draw[box,fill=black!6] (8,247) rectangle (327,371);
\node[box,minimum width=319,minimum height=124,anchor=north west,fill=black!6] (fpga) at (4,251) {};
\node[font=\fontsize{10.4}{11.2}\selectfont\sffamily\bfseries,
  text=black!55] at (163,262) {Decoder FPGAs (data plane)};
\node[bluebox,minimum width=311,minimum height=101,anchor=north west] (shell) at (8,270) {};
\node[smalltitle] at (166,279) {\circledtext{4}\hspace{4pt}QShell FPGA shell};

\node[box,minimum width=142,minimum height=15,fill=white] (pcie) at (154,294)
  {PCIe bridge and control registers};
\begin{scope}[shift={(0,8)}]
\node[tiny,align=center] at (44,294) {QPU\\controllers};
\node[hwmodule,minimum width=42,minimum height=22] (peer) at (44,316) {Peer\\ingress};
\node[hwmodule,minimum width=48,minimum height=22] (rpr) at (98,316) {Stream\\router};
\node[hwmodule,minimum width=50,minimum height=22] (sched) at (156,316) {Decoder\\scheduler};
\qfigRingBuffer{185}{307}{10}
\node[font=\fontsize{5.5}{6}\selectfont\sffamily,inner sep=0pt] at (185,307) {STB};
\node[tiny,anchor=west,align=left] at (199,307) {Sub-threshold\\buffer};
\node[slot,minimum width=198,minimum height=20,anchor=north west] (slots) at (66,336) {};
\node[tiny] at (216,325) {decoder slots};
\node[service,minimum width=40,minimum height=14,fill=posRedFill,draw=posRedLine]
  (uf) at (90,346) {UF};
\node[service,minimum width=40,minimum height=14,fill=posGreenFill,draw=posGreenLine]
  (mwpm) at (140,346) {MWPM};
\node[service,minimum width=40,minimum height=14,fill=posOrangeFill,draw=posOrangeLine]
  (bp) at (190,346) {BP};
\node[service,minimum width=40,minimum height=14,fill=violet!14,draw=violet!60!black]
  (nn) at (240,346) {NN};
\node[hwmodule,minimum width=52,minimum height=22,fill=violet!14,draw=violet!60!black]
  (corr) at (283,316) {Pauli\\frame};
\node[tiny,align=center] at (283,294) {updates to\\controllers};

\draw[fast] (-4,316) -- (peer.west);
\draw[fast] (peer.east) -- (rpr.west);
\draw[fast] (rpr.east) -- (sched.west);
\draw[fast,-] (sched.south) -- (156,332);
\draw[fast,-] (90,332) -- (240,332);
\foreach \decoder/\x in {uf/90,mwpm/140,bp/190,nn/240}{
  \draw[fast] (\x,332) -- (\decoder.north);
  \draw[fast,-] (\decoder.south) -- (\x,357);
}
\draw[fast] (90,357) -- (283,357) -- (corr.south);
\draw[fast] (corr.east) -- (339,316);
\qfigBadge{14}{327}{5}
\end{scope}

\draw[control] (200,228) -- (200,237.5) -- (90,237.5) -- (90,286.5);
\node[tiny,text=green!55!black,fill=white,inner sep=0.4pt] at (145,237.5) {routes and queues};
\draw[control] (98,301.5) -- (rpr.north);
\draw[control] (156,301.5) -- (sched.north);
\draw[provision] (282,228) -- (282,237.5) -- (252,237.5) -- (252,344);
\node[tiny,text=magenta!85!black,fill=white,inner sep=0.4pt] at (256,237.5) {load service};

\qfigArrowLegend{0}{387}{335}{23}{%
  \qfigLegendArrow{12}{399}{package}{14}{slow path}
  \qfigLegendArrow{94}{399}{control}{14}{control}
  \qfigLegendArrow{176}{399}{provision}{14}{load service}
  \qfigLegendArrow{266}{399}{fast}{14}{QEC path}
}

\end{scope}
\end{tikzpicture}
    \caption{\system{} overview. Developers publish decoder services, workloads submit decoder
    requests, the control plane matches requests to cached images and loaded services, and the FPGA
    shell enforces the configured syndrome and correction path.}
    \label{fig:qshell-overview}
\end{figure}

We present \system{}, an FPGA shell co-designed with a host control plane that manages QEC
decoders as services, allowing operators to deploy and share implementations through a common
interface. This section explains the architecture, its decoder-service abstraction, and the
workflow connecting quantum workloads to decoding resources.

\subsection{System Architecture}

\system{} consists of an FPGA shell, a host control plane and an API
(\autoref{fig:qshell-overview}), separating resource management from the processing of individual
syndrome and correction records.

\myparagraph{FPGA shell}
The shell hosts decoder services in reconfigurable slots and connects them to controllers through
\emph{peer streams}, which abstract the underlying communication protocol. It routes syndrome
records to assigned services, schedules access when several streams share a decoder, and processes
correction updates through its local Pauli frame. Co-processor streams additionally connect
services to onboard processors when decoding involves software ($\S$\ref{sec:design-fpga-shell}).

\myparagraph{Control plane}
The control plane manages the FPGA fleet, maintaining a registry of decoder implementations and deciding how
loaded services are allocated among workloads. It checks whether an existing service can accept
additional work or a new service must be provisioned, accounting for compatibility, available
resources, and timing. During execution, the control plane continues monitoring capacity and scheduling new
contexts while hardware processes the assigned streams ($\S$\ref{sec:design-rt-os}).

\myparagraph{API}
Quantum software requests decoding through the API, while operators supply the
controller endpoints and timing requirements needed to connect the workload to a service.
Developers wrap decoder implementations and declare supported formats
and execution requirements in decoder contracts, allowing operators to manage different decoders
through the same calls ($\S$\ref{sec:design-api}).

\subsection{Decoder Services}
\label{sec:overview-services}

A \emph{virtual decoder} represents decoding for a given code and distance under specified timing
requirements, leaving its placement and resource allocation to the control plane. \system{} realizes
virtual decoders through \emph{decoder services}, which wrap implementations with the
interfaces and contracts needed for deployment and sharing.

Decoder services are the primary unit that the control plane manages and allocates on the FPGA shell, which provides
the execution platform through its \emph{decoder slots}. Multiple services can simultaneously run
on the FPGA shell, while each service may process syndromes from one or multiple logical qubits
and be dynamically scheduled to meet their per-round deadlines.

A service receives work through \emph{decode contexts}, each identifying a continuing syndrome
stream together with its decoding requirements, round sequence, and correction state. The control plane
assigns each context to a compatible service after checking that sufficient capacity remains to
meet its deadline, including the effect of sharing on existing contexts, whose syndrome streams
continue arriving while their qubits remain active.

Once a context is assigned to a service, the FPGA schedules its records alongside those of other contexts
assigned to the same service, preserving their ordering while the decoder maintains separate
state for each context when required. This separates the control plane's allocation of decoder capacity from
the scheduling of individual records, allowing services to process multiple streams
without per-record host decisions.

\subsection{System Workflow}

\autoref{fig:qshell-overview} follows a request for surface-code decoding at \distance{9},
with operator-supplied deadlines and controller endpoints.

\myparagraph{Service preparation}
A developer publishes a wrapped Helios implementation~\cite{liyanage_scalable_2023} and its decoder
contract, which the control plane stores in the catalog \circledtext{1}. The workload submits its decoding
requirements through the API, and the operator provides the syndrome source, correction
destination, and deadline \circledtext{2}.

\myparagraph{Service selection}
The control plane selects a compatible, loaded Helios service at \distance{9} that can accept the new
syndrome stream while preserving the timing requirements of existing streams \circledtext{3}.

\myparagraph{Execution}
The driver prepares the context and installs its stream binding and queue limits
\circledtext{4}, after which the shell forwards syndrome records to Helios and returns corrections
to the controller \circledtext{5}. The shell applies supported frame updates locally while the
host monitors services and manages capacity.

\subsection{Technical Challenges and Key Ideas}\label{sec:overview-challenges}
Providing virtual decoders requires addressing four challenges, from integrating different
decoder families to sharing resources within QEC timing requirements.

\myparagraph{\#1: Decoder family diversity}
Decoder families differ in their syndrome and correction formats, accuracy, and execution time,
so integrating them requires more than a common hardware interface. The platform must know which
inputs a decoder accepts and how its results can be used before assigning it to a workload.

\myidea{} Each decoder service declares its supported formats and execution requirements in a
contract, while a wrapper adapts compatible input records to the decoder's native interface.
A common record header lets the shell route different payload formats through the same logic,
with the control plane checking producer and service compatibility before scheduling
($\S$\ref{sec:design-api}).

\myparagraph{\#2: Decoder virtualization}
Decoder images target particular FPGA slots, while some implementations also require an onboard
processor. Supporting a virtual decoder across these arrangements requires the platform to preserve
the identity and correction state of each syndrome stream independently of the assigned slot.

\myidea{} The control plane selects a compatible image and its required resources, while the shell uses
context identifiers to route syndrome records and return corrections to the appropriate controller.
Pauli frames remain in the shell across decoder-image changes, keeping accumulated corrections
associated with their logical qubits ($\S$\ref{sec:design-fpga-shell}).

\myparagraph{\#3: Decoder demand under increasing qubit counts}
Each additional logical qubit produces syndromes that require decoding, increasing the demand on
a finite set of FPGA resources. Sharing an existing decoder uses spare processing
capacity but adds waiting time, while deploying another instance consumes a slot and requires
reconfiguration.

\myidea{} The control plane considers loaded services and prebuilt images together, reusing existing
capacity when the additional stream preserves the timing requirements of streams already served.
When reuse is unsuitable, it checks whether another service fits the remaining
FPGA and processor resources ($\S$\ref{sec:design-rt-os}).

\myparagraph{\#4: Strict decoder deadlines}
A decoder that meets its deadline in isolation may exceed it when routing and waiting for access
are included, particularly when its execution time varies with the syndrome input. Scheduling
must account for the complete decoding stage and each service's load.

\myidea{} The control plane checks that routing, queueing, and decoder execution fit within the decoding
budget before scheduling additional streams. Decoder contracts supply the
execution and waiting-time bounds, while hardware routes and schedules individual records without
host intervention ($\S$\ref{sec:design-deadlines}).

\section{\system{} Hardware}
\label{sec:design}
\label{sec:design-fpga-shell}
\label{sec:design-routing}

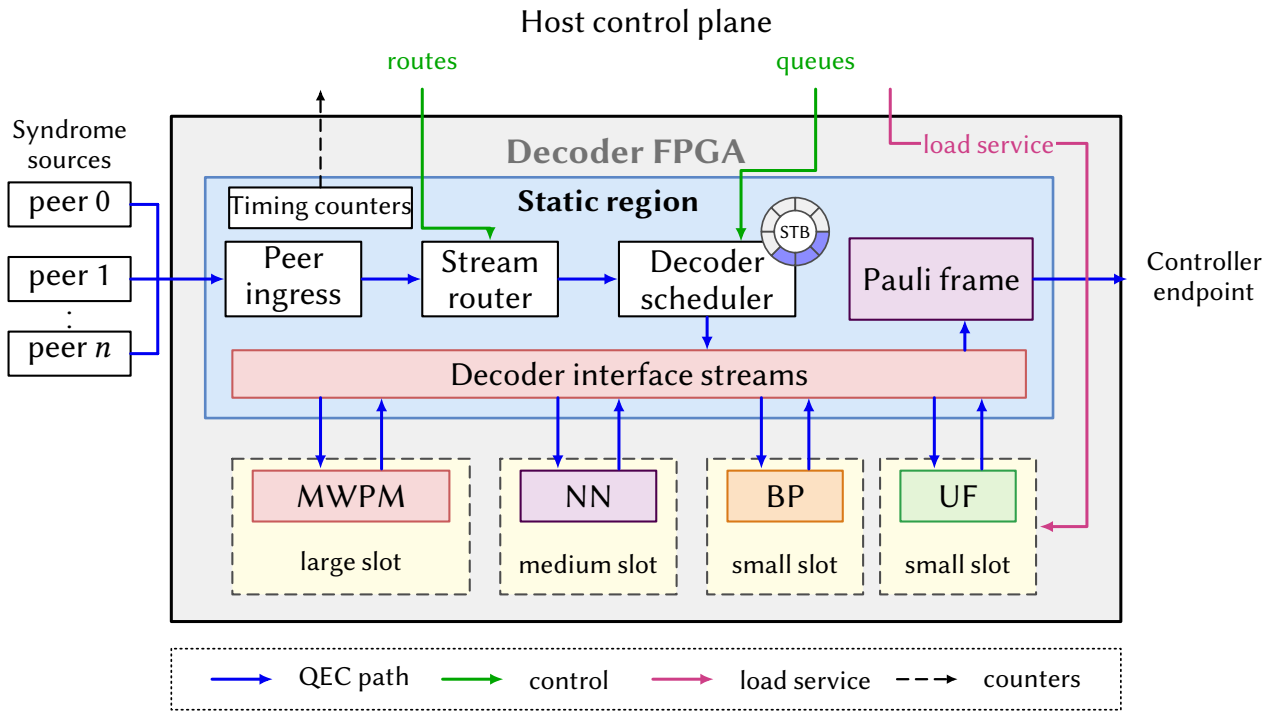
\begin{figure}[t]
    \centering
    \resizebox{\columnwidth}{!}{\begin{tikzpicture}[
  qshell figure,
  font=\fontsize{9.9}{10.7}\selectfont\sffamily,
  tiny/.style={font=\fontsize{8.1}{8.9}\selectfont\sffamily},
  fpga/.style={box,fill=black!6,draw=black,line width=0.8pt},
  static/.style={box,fill=posBlueFill,draw=posBlueLine,line width=0.7pt},
  module/.style={box,minimum width=40,minimum height=22},
  streambar/.style={box,fill=posRedFill,draw=posRedLine,line width=0.55pt},
  slot/.style={box,densely dashed,draw=black!70,line width=0.55pt,fill=yellow!12},
  service/.style={box,minimum width=56,minimum height=15},
  peer/.style={box,minimum width=36,minimum height=13},
]

\node[tiny,align=center] at (26,32) {Syndrome\\sources};
\node[peer] (peer0) at (26,50) {peer 0};
\node[peer] (peer1) at (26,72) {peer 1};
\node[font=\fontsize{8}{8}\selectfont] at (26,83) {$\vdots$};
\node[peer] (peern) at (26,94) {peer $n$};
\node at (196,-3) {Host control plane};
\node[tiny,align=center,anchor=west] at (340,72) {Controller\\endpoint};

\draw[fpga] (56,24) rectangle (336,173);
\node[font=\fontsize{10.7}{11.4}\selectfont\sffamily\bfseries,
  text=black!55] at (190,34) {Decoder FPGA};

\draw[static] (66,42) rectangle (316,113);
\node[font=\fontsize{9.4}{10.1}\selectfont\sffamily\bfseries] at (185,50)
  {Static region};
\node[box,minimum width=52,minimum height=12,
  font=\fontsize{8.1}{8.9}\selectfont\sffamily] (counters) at (100,51) {Timing counters};
\draw[reference] (100,45) -- (100,16);
\node[module] (ingress) at (92,72) {Peer\\ingress};
\node[module] (router) at (150,72) {Stream\\router};
\node[module,minimum width=52] (sched) at (214,72) {Decoder\\scheduler};
\qfigRingBuffer{240}{58}{10}
\node[font=\fontsize{5.5}{6}\selectfont\sffamily,inner sep=0pt] at (240,58) {STB};
\node[module,fill=violet!14,draw=violet!60!black,minimum width=54,minimum height=24]
  (frame) at (283,72) {Pauli frame};
\node[streambar,minimum width=234,minimum height=14] (streams) at (191,100)
  {Decoder interface streams};

\draw[slot] (74,125) rectangle (144,165);
\draw[slot] (153,125) rectangle (205,165);
\draw[slot] (214,125) rectangle (260,165);
\draw[slot] (265,125) rectangle (311,165);
\node[service,minimum width=58,fill=posRedFill,draw=posRedLine] (mwpm) at (109,136) {MWPM};
\node[service,minimum width=40,fill=violet!14,draw=violet!60!black]
  (nn) at (179,136) {NN};
\node[service,minimum width=34,fill=posOrangeFill,draw=posOrangeLine] (bp) at (237,136) {BP};
\node[service,minimum width=34,fill=posGreenFill,draw=posGreenLine] (uf) at (288,136) {UF};
\node[tiny] at (109,156) {large slot};
\node[tiny] at (179,156) {medium slot};
\node[tiny] at (237,156) {small slot};
\node[tiny] at (288,156) {small slot};

\draw[fast,-] (44,50) -- (52,50) (44,94) -- (52,94) (52,50) -- (52,94);
\draw[fast] (44,72) -- (ingress.west);
\draw[fast] (ingress.east) -- (router.west);
\draw[fast] (router.east) -- (sched.west);
\draw[fast] (sched.south) -- (214,93);
\draw[fast] (100,107) -- (100,128);
\draw[fast] (170,107) -- (170,128);
\draw[fast] (230,107) -- (230,128);
\draw[fast] (281,107) -- (281,128);
\draw[fast] (118,128) -- (118,107);
\draw[fast] (188,128) -- (188,107);
\draw[fast] (244,128) -- (244,107);
\draw[fast] (295,128) -- (295,107);
\draw[fast] (290,93) -- (290,84);
\draw[fast] (frame.east) -- (338,72);

\draw[control] (130,16) -- (130,57) -- (150,57) -- (router.north);
\node[tiny,anchor=base,text=green!65!black] at (130,10) {routes};
\draw[control] (246,16) -- (246,40) -- (224,40) -- (224,61);
\node[tiny,anchor=base,text=green!65!black] at (246,10) {queues};
\draw[provision] (268,16) -- (268,32) -- (326,32) -- (326,145) -- (312,145);
\node[tiny,text=magenta!85!black,fill=black!6,inner sep=0.5pt] at (297,32) {load service};

\qfigArrowLegend{56}{181}{280}{18}{%
  \qfigLegendArrow{68}{190}{fast}{18}{QEC path}
  \qfigLegendArrow{136}{190}{control}{18}{control}
  \qfigLegendArrow{198}{190}{provision}{18}{load service}
  \qfigLegendArrow{270}{190}{reference}{18}{counters}
}

\end{tikzpicture}}
    \caption{\system{} FPGA shell. Syndromes flow from peer streams through decoder services,
    whose corrections update the local Pauli frame and return to controllers. Host control configures
    services, routes, and queues without participating in per-round processing.}
    \label{fig:qshell-fpga-shell}
\end{figure}

\looseness=-1
\system{} keeps syndrome and correction processing on a fast path within the FPGA, so ongoing
decoding does not require host intervention. The static region routes records, schedules decoder
access, and maintains the Pauli frame, while a separate slow path over PCIe lets the host configure
services and routes (\autoref{fig:qshell-fpga-shell}).

\subsection{Decoder Slots}

Decoder footprints follow code distance, so whole-device allocation strands most of the fabric
($\S$\ref{sec:bg-fpga}). \system{} provides \emph{decoder slots} as execution environments for
decoder services, each occupying an independently programmable \ac{pr} region. Loading a service fills the
slot with the decoder image, while the surrounding shell retains the shared communication logic and
Pauli frame across slot reconfiguration.

\myparagraph{Slot classes}
Shell compilation fixes the size of slots to the small, medium and large slot classes accommodating
the footprints of different decoder families and code distances ($\S$\ref{sec:bg-fpga}). Developers
compile decoder services for all sufficiently large decoder classes, producing separate bitstreams
that are automatically managed by the control plane. When placing a service, the control plane can select a compatible
bitstream for a larger slot class if no slot of the smallest suitable class is available.

\myparagraph{Service interface}
Each service image wraps the decoder logic into the standard \system{} interface, which
includes the syndrome and correction streams, together with the control interface for
host-side lifecycle operations. The wrapper validates the syndrome format, converts it to the
native format for the decoder and packages decoder outputs into standard correction records. This
allows developers to integrate existing decoders into \system{} by wrapping their interfaces
without redesigning them for the shell.

\myparagraph{Hybrid services}
Decoders such as MicroBlossom split work between an accelerator and a software control
loop~\cite{microblossom}.
A \emph{hybrid service} is a decoder service that relies on software
executing alongside its decoder logic on the FPGA. \system{} supports such services when an onboard processor is available, binding
that processor exclusively to the service and connecting it to the decoder slot through a
co-processor stream.

The slot forwards complete decode requests to firmware, which runs the software part of the
decoder, accesses the accelerator through local MMIO, and returns correction records through the
response stream, keeping the entire exchange on-device. The decoder contract identifies the
required processor and combined execution time, allowing the control plane to account for both resources
during allocation and track the processor as occupied until the service releases it.

\subsection{Peer Streams for Decoder Communication}

\system{} is designed to integrate into a larger \acs{ftqc} stack that delivers syndrome records to
the decoder FPGA over a low-latency connection within the round budget. Different platforms may use different communication
technologies~\cite{riverlane_qeci,qeciphy,amd_aurora}, which \system{} abstracts through a
\emph{peer stream} so that decoder services can receive syndromes and return
corrections independently of the underlying protocol.

\myparagraph{Transport and context fields}
The transport side identity differs from the decoder context to enable a peer to transport
multiple decoder contexts and a decoder to receive contexts from multiple peers. The transport side
identifies the peer endpoint and gives the control plane a latency bound ($T_{peer}$), while the QEC side
identifies the decode context, round, and end-of-round marker, which the stream router uses to
enforce round ownership and direct corrections to the right endpoint. This separation allows one
peer to carry multiple decode contexts when the agreed schema permits multiplexing, and multiple
peers to target one decoder service for different contexts.

\myparagraph{Producer records}
\system{} standardizes the record header used to route syndrome traffic and decoder services declare
their accepted payload formats. The producer encodes its input in a compatible format, and the control plane
checks the declared format and payload bounds before scheduling the stream. The shell forwards the
payload unchanged to the service wrapper, allowing different formats to share the router.

\subsection{Stream Router}

The \emph{stream router} is the component that directs syndromes on the path installed by the control plane,
enabling each decoder context to reach its assigned decoder without host-side intervention.

\myparagraph{Installed routes}
After scheduling a context, the control plane installs a route-table entry that associates its permitted
source endpoint with a decoder service and correction destination. The entry records the accepted
format and route version, remaining active across records until the route is updated
or released.

\myparagraph{Record forwarding}
Using the source identity supplied by peer ingress, the router checks each record's header against
the context's installed route, including its format identifier and length. For a valid record, the
router stamps the selected destination and route version and forwards the payload unchanged to
the decoder scheduler. Routing determines which service receives the record, while the scheduler
arbitrates access among the contexts assigned to that service and preserves complete records during
transmission.

\myparagraph{Route updates}
When management requests a decoder change, the router records the new destination but keeps
sending input to the current decoder until the producer marks the end of its decoding round or
window. Subsequent input goes to the new decoder, while corrections still arriving from the
previous decoder are checked against the earlier route. This change requires the new decoder to
be ready to process the incoming data, including any history it needs, because the router redirects
records without transferring decoder state.

\subsection{Timesharing}

\looseness=-1
A decoder's service rate typically exceeds one qubit's syndrome rate, leaving capacity to spare.
Timesharing allows a loaded decoder service to process syndrome streams from multiple logical
qubits when its capacity and timing contract permit sharing. The decoder scheduler selects among
the contexts assigned to that service and forwards each selected record in full, preserving the
order of records within each context and keeping each record's contents together during
transmission.

\myparagraph{Isolation}
A service can be shared only when its contract supports independent execution for multiple
contexts, either through stateless decoding or through separate decoder state for each context.
The decoder implementation maintains that private state, while the shell checks record identities
against installed routes to keep syndrome and correction traffic associated with the owning
context.

\subsection{Sub-threshold Buffering}
\label{sec:design-buffering}

Syndrome records from different logical qubits arrive together while their shared decoder is
busy, requiring storage in a ring buffer before the scheduler can forward each record. We call
this \emph{sub-threshold buffering}, where the threshold is the decoding budget and the waiting
time remains small enough for routing and decoding to finish within it. For a 1~$\mu$s budget,
a record may wait only for the time left after routing and decoding, absorbing brief contention
without unbounded backlog.

\myparagraph{Priority}
Controllers indicate which syndrome records are needed by pending quantum operations, such as
$T$ gates waiting for a decoded result \cite{decoding_2023}. When several records are buffered, the scheduler scans
the ring buffer to prioritize those records, preserving order within each decode
context while prioritizing urgent work over independent streams.

For a service~$s$ with $n$ assigned syndrome streams, the contract specifies the waiting-time bound
$T_{queue}(s,n)$ under its declared input rates and buffering model. Before scheduling another
stream, the control plane checks this bound against the remaining time for both the new stream and those
already using the service. Hardware enforces the configured queue limits, which account for waiting
time rather than buffer capacity alone, and reports occupancy and timing through counters.

\subsection{Correction Return and Frame Boundary}

The correction-return path closes the \acs{qec} feedback loop by updating the Pauli frame used to
interpret later measurements or determine conditional control operations for the QPU. Since the
controller may need to receive updates before issuing dependent operations, \system{} maintains each
context's frame in the static shell and applies corrections without host intervention, retaining
correction state on the FPGA.

\myparagraph{Frame storage}
The shell stores separate $X$ and $Z$ syndrome correction vectors for each decode context, with each bit identifying a detector.
Correction records specify XOR masks, allowing the shell to accumulate corrections into the existing vectors.
Because applying the same XOR twice cancels its effect, the correction-validation logic rejects duplicate records.

\myparagraph{Correction processing}
After checking the correction ownership, the shell buffers the complete update and validates its frame
generation, indices, and masks before modifying any stored bits. Updates spanning several words
may require multiple cycles, during which the context remains locked so that neither another
correction nor a management operation can observe a partial update. After commit, the shell forwards the record as an
applied-update delta and holds it unchanged until the downstream consumer is ready to accept it.

\subsection{Deadline-Bounded Fast Path}
\label{sec:design-deadlines}
An operation is blocked until its correction arrives, regardless of how long the decoder itself took to produce it. \system{} therefore schedules decoder services against a decoding budget that covers
routing, queueing, and decoder execution, using
\[
\boxed{T_{\mathrm{QShell}} = T_{route} + T_{queue} + T_{decoder} < \text{Decoding Budget}}
\]
where $T_{route}$ covers stream-router lookup, $T_{queue}$ covers waiting for decoder access, and
$T_{decoder}$ comes from the service timing contract. The complete feedback path also includes
peer-stream transport, $T_{peer}$, and correction processing and return, $T_{correction}$, whose
timing budgets are determined by the operator based on its communication and
control interfaces.

We set the decoding budget to 1~$\mu$s for superconducting systems, whereas alternative platforms support higher decoding budgets \cite{neutral_atoms_latency, alphaqubit2}.
For a sufficiently fast decoder, the control plane can meet this budget
by scheduling the workload so that routing, queueing, and decoding together complete within the
available time.

\myparagraph{Fallback}
Some decoders have input-dependent execution times~\cite{relaybp} and may approach their timing
limits under demanding inputs. Before execution, the control plane can reserve a fallback decoder service
whose complete path satisfies the same timing rule, which enables the shell to dynamically switch
to it after a cut-off boundary. This helps ensure that the deadline is still met, albeit with
possibly worse logical error rate.

\section{\system{} Control Plane}
\label{sec:design-rt-os}
\label{sec:design-provisioning}

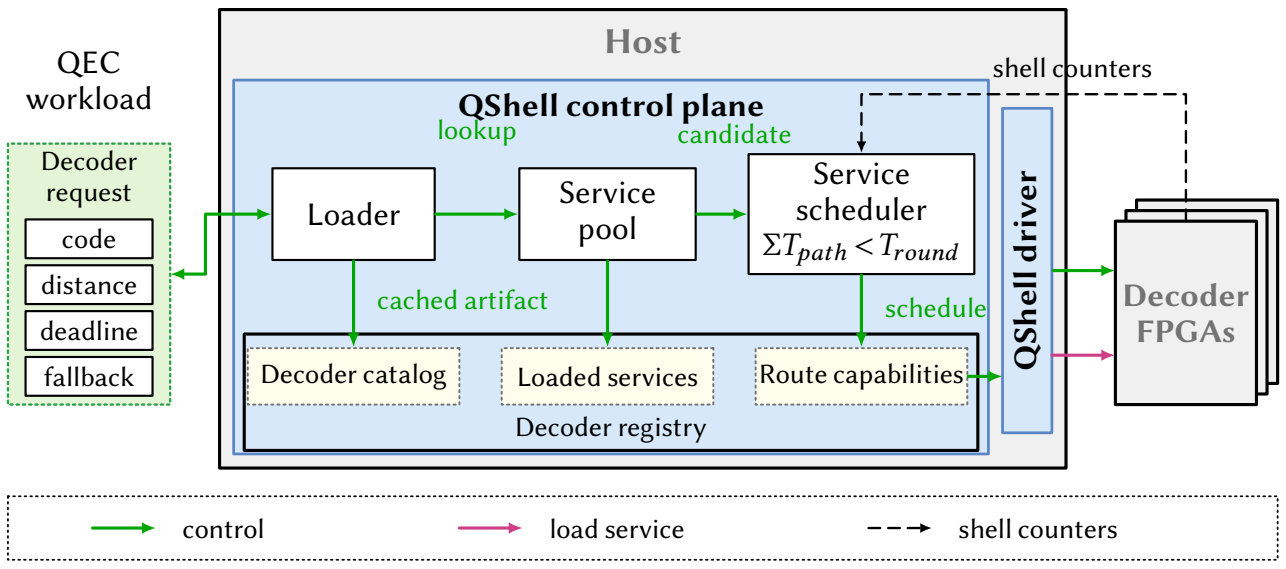
\begin{figure}[t]
    \centering
    \resizebox{\columnwidth}{!}{\begin{tikzpicture}[
  qshell figure,
  font=\fontsize{9.4}{10.1}\selectfont\sffamily,
  tiny/.style={font=\fontsize{8.0}{8.8}\selectfont\sffamily},
  worker/.style={box,fill=black!6,draw=black,line width=0.8pt},
  os/.style={box,fill=posBlueFill,draw=posBlueLine,line width=0.7pt},
  module/.style={box,fill=white,minimum width=46,minimum height=26},
  state/.style={box,densely dotted,fill=yellow!9,draw=black!55,line width=0.5pt,
    minimum width=60,minimum height=16,align=center,
    font=\fontsize{8.0}{8.8}\selectfont\sffamily},
  chip/.style={box,fill=white,minimum width=36,minimum height=11,
    font=\fontsize{8.0}{8.8}\selectfont\sffamily},
  bidir/.style={{Latex[length=3.6pt,width=3.0pt]}-{Latex[length=3.6pt,width=3.0pt]}},
]

\node[align=center] at (23,24) {QEC\\workload};
\draw[densely dotted,line width=0.6pt,fill=posGreenFill,draw=posGreenLine]
  (0,42) rectangle (46,116);
\node[tiny,align=center] at (23,52) {Decoder\\request};
\node[chip] at (23,69) {code};
\node[chip] at (23,82) {distance};
\node[chip] at (23,95) {deadline};
\node[chip] at (23,108) {fallback};

\draw[worker] (60,4) rectangle (300,134);
\node[font=\fontsize{10.4}{11.2}\selectfont\sffamily\bfseries,
  text=black!55] at (180,13) {Host};
\draw[os] (64,24) rectangle (278,130);
\node[font=\fontsize{9.4}{10.1}\selectfont\sffamily\bfseries] at (171,32) {QShell control plane};
\node[module] (prov) at (98,62) {Loader};
\node[module,minimum width=50] (mgr) at (170,62) {Service\\pool};
\node[module,minimum width=64,minimum height=34] (adm) at (242,62)
  {Service\\scheduler\\$\Sigma\,T_{path} < T_{round}$};

\draw[draw=black,line width=0.8pt] (67,96) rectangle (275,129);
\node[state] (catalog) at (98,108) {Decoder catalog};
\node[state] (loaded) at (170,108) {Loaded services};
\node[state] (bindings) at (242,108) {Route capabilities};
\node[tiny] at (171,123) {Decoder registry};
\node[box,fill=posBlueFill,draw=posBlueLine,line width=0.7pt,
  minimum width=14,minimum height=92] (driver) at (289,78) {};
\node[rotate=90,font=\fontsize{9.4}{10.1}\selectfont\sffamily\bfseries]
  at (driver.center) {QShell driver};

\draw[worker] (320,58) rectangle (360,110);
\draw[worker] (317,61) rectangle (357,113);
\draw[worker] (314,64) rectangle (354,116);
\node[align=center,font=\fontsize{9.4}{10.1}\selectfont\sffamily\bfseries,
  text=black!55] at (334,90) {Decoder\\FPGAs};

\draw[control,bidir] (46,79) -- (56,79) -- (56,62) -- (prov.west);
\draw[control] (prov.east) -- (mgr.west);
\draw[control] (mgr.east) -- (adm.west);
\node[tiny,text=green!65!black] at (133,39) {lookup};
\node[tiny,text=green!65!black] at (206,39) {candidate};
\draw[control] (prov.south) -- node[right=3pt,tiny,pos=.45] {cached artifact} (catalog.north);
\draw[control] (mgr.south) -- (loaded.north);
\draw[control] (adm.south) -- node[right=3pt,tiny,pos=.45] {schedule} (bindings.north);
\draw[control] (bindings.east) -- (282,108);
\draw[control] (driver.east) -- (314,78);
\draw[provision] (296,102) -- (314,102);

\draw[reference] (334,64) -- (334,28) -- (242,28) -- (adm.north);
\node[tiny,anchor=base east] at (328,23) {shell counters};

\qfigArrowLegend{0}{142}{360}{18}{%
  \qfigLegendArrow{24}{151}{control}{18}{control}
  \qfigLegendArrow{128}{151}{provision}{18}{load service}
  \qfigLegendArrow{244}{151}{reference}{18}{shell counters}
}
\end{tikzpicture}}
    \caption{\system{} control plane. It selects a compatible decoder service, checks its timing, and
    configures the FPGA through the driver, reusing loaded services when possible. Hardware counters
    report resource use and timing for later scheduling.}
    \label{fig:qshell-os}
\end{figure}

The \system{} control plane manages available decoder services, allocates them on the FPGA shell and schedules
syndromes onto them based on decoder contracts and current FPGA state
(\autoref{fig:qshell-os}). For each request, it selects a compatible service, checks that
added work preserves existing timing guarantees, and configures the shell to carry
records without host intervention.

\subsection{Decoder Registry}

The decoder registry lets developers publish decoder implementations for use by future
\acs{qec} workloads.

\myparagraph{Decoder catalog}
Developers submit decoder images along with their contracts to the decoder catalog, which indexes
them according to their decoder contract \autoref{tab:decoder-manifest}. The catalog is queried
at deployment time to identify suitable decoder services and their required resources.

\myparagraph{Service pool}
The service pool tracks the images occupying FPGA slots, their processor allocations, and the
contexts assigned to them. Each context's route capability records its service, communication
endpoints, and approved timing and queue limits, allowing the loader to check existing commitments
when considering reuse. Shell counters update service status and timing, while the pool's resource
state identifies available FPGAs and slots for new placements.

\subsection{Deadline-Aware Loading}

The loader first searches the registry for a loaded service matching the request, preferring an
available instance for dedicated use before considering timesharing an occupied service. Both
choices avoid reconfiguration, but sharing is considered only when its contract bounds the added
waiting time, with the service scheduler checking each candidate before selection
(Algorithm~\ref{alg:deadline-aware-provisioning} in Appendix~\ref{app:prototype}).

\myparagraph{Slot placement}
If no loaded service qualifies, the loader considers cached images compiled for the target FPGA
and an available slot, checking that the decoder fits and its communication endpoints are
reachable. Hybrid services additionally require an available onboard processor, whose allocation
is checked alongside the slot before the candidate proceeds to timing evaluation. The loader
rejects the request when neither reuse nor new placement satisfies these conditions and the
requested deadline.

\subsection{Scheduling, Timesharing, and Fallback}

Before scheduling a context onto a service, the service scheduler checks format identifiers and
payload bounds against the decoder contract and evaluates the timing rule in
$\S$\ref{sec:design-deadlines}. Candidates with missing timing bounds, incompatible formats, or
insufficient slack are rejected before the driver installs their routes, keeping these checks off
the live record path.

\myparagraph{Timesharing policy}
For a service~$s$ with $n_s$ assigned streams, the scheduler evaluates another stream using
$T_{queue}(s,n_s+1)$ and rechecks the deadlines of existing streams and reserved alternatives.
Sharing requires a contract describing context handling, buffering, service rate, and stream
limits that the hardware scheduler can enforce, so a new context cannot use
another stream's capacity.

\myparagraph{Fallback policy}
The request determines which alternative decoder families and accuracy levels are acceptable,
allowing the control plane to reserve a compatible service after checking its complete path against the
same deadline. This reservation counts against the alternative service's context and queue
capacity even while inactive, preserving capacity for activation ($\S$\ref{sec:design-routing}).

\myparagraph{Runtime feedback}
The control plane uses status and timing snapshots to update the service pool, stopping new assignments to
services whose observed behavior exceeds their contracts while hardware can activate a previously
reserved alternative under the policy described in $\S$\ref{sec:design-deadlines}.

\myparagraph{\system{} driver}
After a candidate passes these checks, the driver loads its image if needed, prepares the decoder
context, and installs the route and queue limits through the shell's slow-path control interface.
The driver also reads counters for the service pool, keeping the loader and scheduler independent
of device-specific register access and reconfiguration.

\section{\system{} API and Programming Model}
\label{sec:design-api}
\label{sec:design-lock-in}

The \system{} programming model separates decoding requirements from deployment choices, allowing
workloads to request decoding, developers to publish implementations, and operators to control how
FPGA resources are allocated through a common set of interfaces.

\myparagraph{Decoder requests}
A workload specifies the code, decoder family, and problem size, while the operator supplies the
syndrome source, correction destination, and deadline. The control plane uses these requirements and the
acceptable alternatives to select a service through the scheduling procedure in
$\S$\ref{sec:design-rt-os}.

\myparagraph{Decoder contracts}
Developers publish each decoder image with a contract describing its supported decoding problems
and record formats, required resources, timing bounds, and conditions for sharing. The control plane checks
these declarations at registration and when scheduling streams, using the fields listed in
\autoref{tab:decoder-manifest} in the appendix.

\myparagraph{Operator API}
Operators use the methods in \autoref{tab:operator-api} to register images, manage loaded services,
and configure context bindings, with the runtime checking requests against contracts and existing
resource commitments. The API also supports route changes, fallback configuration, and status
queries, as illustrated in $\S$\ref{app:operator-api-example}.

\begin{table}[t]
    \centering
    \footnotesize
    \renewcommand{\arraystretch}{1.0}
    \setlength{\tabcolsep}{3pt}
    \caption{Host-side C++ operator methods.}
    \label{tab:operator-api}
    \begin{tabular}{@{}lll@{}}
        \toprule
        C++ class & Method & Operation \\
        \midrule
        \texttt{decoder\_catalog} & \texttt{register\_artifact} & Register image \\
        \texttt{control\_plane\_driver} & \texttt{load\_image} & Program image \\
        \texttt{admission\_executor} & \texttt{admit} & Check and bind \\
         & \texttt{release} & Release context \\
         & \texttt{evict} & Unload unused \\
        \texttt{control\_client} & \texttt{stage\_route} & Stage route \\
         & \texttt{install\_route\_fallback} & Set fallback \\
         & \texttt{read\_route\_binding} & Read route \\
        \bottomrule
    \end{tabular}
\end{table}

Before a context's resources are reused, release disables new route input and waits for
outstanding records and corrections to be resolved, preserving the associated state until cleanup
is safe. A failed or incomplete release retains resources for recovery, protecting later
allocations from delayed output.

\section{Evaluation}
\label{sec:evaluation}
We evaluate \system{} across six dimensions, covering decoder-service generality
($\S$\ref{sec:eval-generality}), FPGA capacity ($\S$\ref{sec:eval-capacity}), fast-path overhead
($\S$\ref{sec:eval-overheads}), logical error rate under load ($\S$\ref{sec:eval-tradeoff}), latency
and backlog ($\S$\ref{sec:eval-routing}), and deployment automation ($\S$\ref{sec:eval-automation}).
Together they assess decoder support, the benefits and costs of sharing, and system behavior
under increasing decoding demand.

    \begin{figure*}[t]
        \centering
        \includegraphics[width=\textwidth]{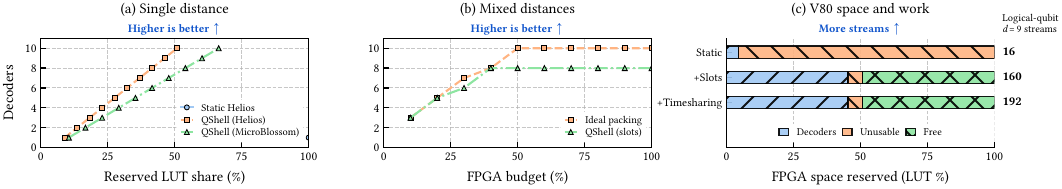}
        \caption{V80 capacity for (a) single and (b) mixed code distances, with (c) reserved
                space and \distance{9} logical qubit streams. Each stream supplies one job per nine
                rounds at a 1~$\mu$s cadence. Static supports 16 streams without backlog, adding
                slots and timesharing scales this assignment across ten services. Unusable space
        includes infrastructure and unused reservations.} \label{fig:eval-capacity}
    \end{figure*}
    
\myparagraph{Experimental setup}
    We implement \system{} in SystemVerilog with a C++ runtime on an x86 host, targeting U280 and V80
    FPGAs through Coyote's infrastructure~\cite{coyote,coyote_v2}. Decoder wrappers integrate
    Helios~\cite{liyanage_scalable_2023} and MicroBlossom~\cite{microblossom}, with MicroBlossom's
    software running either on the host or as C firmware on the V80's onboard R5 processor.
    We use implementation reports and RTL simulation to characterize resource usage and latency,
    and use Stim~\cite{stim_gidney} to generate syndromes by simulating rotated surface-code memory
    circuits under the SI1000 noise model~\cite{perlin2023_qldpc, si1000_error_model}.
    Detailed implementation and platform information appear in $\S$\ref{app:prototype}.

\myparagraph{Baselines}
    Our main comparison is between \system{} and \emph{Static} deployment, which dedicates an FPGA to
    one decoder with fixed syndrome and correction connections. The capacity experiment uses \emph{Ideal packing} to remove restrictions on the mix of slot classes within the
    same resource budget, while the logical-error experiment uses \emph{Optimal} to process
    all inputs with the same decoder algorithm and no capacity-related losses. Each experiment states
    which configurations it compares and how excess work is handled.

\subsection{Decoder-Service Generality}\label{sec:eval-generality}

    \myparagraph{RQ1} \emph{Can \system{} represent multiple decoder families, distances, and FPGA
    targets through one service interface?}

    \myparagraph{Methodology}
        We evaluate two decoder families introduced in $\S$\ref{sec:bg-qec}, selecting
        Helios~\cite{liyanage_scalable_2023} to represent \emph{clustering} and
        MicroBlossom~\cite{microblossom} to represent \emph{matching}. Helios exercises our FPGA logic support primarily,
        whereas MicroBlossom combines a software algorithm with a sizeable FPGA component.
        We consider \distance{3} and \distance{9} configurations, and for MicroBlossom we
        consider software execution on either the host or a co-processor.

    \myparagraph{Results}
        \system{} supports both clustering and matching through the evaluated Helios and MicroBlossom
        services, with \distance{3} configurations on U280 and V80 and \distance{9} configurations on V80
        (\autoref{tab:helios-resource-usage}). MicroBlossom supports software execution on either the host
        or an onboard processor, with the latter restricted to V80 because U280 lacks a co-processor.
        Both families use the same service interface, while their contracts capture the device and
        processor requirements constraining placement.

    \takeaway{\textbf{RQ1 takeaway.} Decoder services enable the same control plane and shell to manage different
    decoder families and code distances across FPGAs with different resource capacities, from FPGA-only
    execution on the smaller U280 to hybrid execution on the larger V80 and its onboard
    processor.}

\subsection{Capacity and Utilization}\label{sec:eval-capacity}\label{sec:eval-single-capacity}\label{sec:eval-utilization}

    \myparagraph{RQ2} \emph{How many decoder services can \system{} place on one FPGA, and how much
    useful capacity does slotting recover?}

    \myparagraph{Methodology}
        We compare static allocation, which reserves the entire device for one decoder, with decoder
        services on the V80 using a resource model based on implementation reports. Service capacity is
        limited by the available FPGA resources, the space taken by the shared shell, and a maximum of ten
        slots, with shared resources counted once and each service assigned a compatible slot.

    \myparagraph{Distances}
        Our single-distance comparison considers Helios and MicroBlossom at
        \distance{9}, with a separate shell layout of ten suitable slots for each decoder. The mixed-distance
        comparison instead uses four small, three medium and three large slots to place two \distance{3}
        and eight \distance{9} services, split equally between the decoder families. Ideal packing retains
        the same slot sizes, shared shell cost and ten-slot limit, but allows any mix of slot classes
        within the FPGA resource budget. These are alternative layouts fixed before deployment, not
        runtime changes to slot boundaries.

    \begin{table}[t]
        \centering
        \setlength{\tabcolsep}{4pt}
        \renewcommand{\arraystretch}{1.0}
        \footnotesize
        \begin{tabular*}{\columnwidth}{@{\extracolsep{\fill}}llcrrr@{}}
            FPGA & Configuration & Distance & LUT (\%) & FF (\%) & BRAM (\%) \\
            \midrule
            U280 & Resident shell & -- & 3.72 & 1.81 & 4.81 \\
            \cmidrule(l){2-6}
                 & Helios & \distance{3} & 14.00 & 9.56 & 14.53 \\
                 & MicroBlossom & \distance{3} & 16.8 & 10.2 & 8.4 \\
            \midrule
            V80  & Resident shell & -- & 1.70 & 0.80 & 2.50 \\
            \cmidrule(l){2-6}
                 & Helios & \distance{3} & 5.2 & 4.1 & 3.8 \\
                 & MicroBlossom & \distance{3} & 7.6 & 4.8 & 4.2 \\
                 & Helios & \distance{9} & 8.79 & 4.56 & 4.00 \\
                 & MicroBlossom & \distance{9} & 10.30 & 4.64 & 4.06 \\
        \end{tabular*}
        \caption{FPGA resource usage, including shared infrastructure in decoder rows and separate
        resident \system{} usage.}
        \label{tab:helios-resource-usage}
        \label{tab:eval-shell-utilization}
    \end{table}

    \myparagraph{Capacity}
    For single-distance deployments, the model fits ten Helios decoders using 50.9\% of V80 LUTs or
    ten MicroBlossom decoders using 66.4\%, including the shared shell and slot reservations
    (\autoref{fig:eval-capacity}a). The mixed layout fits eight of the ten requested services, compared
    to all ten with ideal packing (\autoref{fig:eval-capacity}b), because its six medium and large slots
    cannot accommodate all eight \distance{9} decoders despite free small slots.

    \myparagraph{Utilization}
    Static allocation reserves the whole FPGA even though one Helios decoder and its infrastructure
    occupy only 7.0\% of its LUTs (\autoref{fig:eval-capacity}c). Slots allow ten decoders to share the
    device while leaving 49.1\% unallocated, although some space inside each slot remains unused.
    The Figure~\ref{fig:eval-routing-fallback} workload model finds that one static decoder sustains
    16 streams without backlog. Ten fixed slot assignments scale this to 160 streams, while the same
    ten services reach the first near-overload point at approximately 192 timeshared streams.

    \takeaway{\textbf{RQ2 takeaway.} Slotting fits ten Helios decoders within 50.9\% of V80 LUTs,
    scaling fixed assignments from 16 to 160 streams. Timesharing uses the same space to serve
    approximately 192 streams before backlog appears.}

\subsection{Fast-Path Overheads}\label{sec:eval-overheads}

    \myparagraph{RQ3} \emph{What latency and space overhead does \system{} add?}

    \myparagraph{Methodology}
    We evaluate the additional latency and FPGA resources required to integrate decoder services
    into \system{}, using the native decoder and its interface as the baseline. The latency comparison
    excludes peer transport, which both deployments require, while resource overhead is estimated
    from the additional shell and adapter logic in the implementation reports. Detailed measurement
    conditions appear in $\S$\ref{app:overhead-methodology}.

\begin{figure}[t]
        \centering
        \includegraphics[width=\columnwidth]{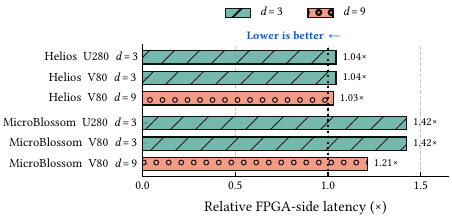}
        \caption{Circuit-level latency relative to native execution, excluding peer transport.}
        \label{fig:eval-system-overheads}
    \end{figure}

    \myparagraph{Latency overhead}
    The service adapter adds buffering and record handling around the native decoder interface,
    increasing the simulated Helios \distance{9} path from 1508 ns to 1552 ns, or approximately 3\%
    (\autoref{fig:eval-system-overheads}). The native interface and correction serialization account
    for most of this path, so the adapter contributes only a small fraction of the total latency.
    MicroBlossom incurs higher overhead because our host-driven interface frames each accelerator
    command separately, while Helios pays this cost once per decode.
    This experiment isolates adapter handling, with shared routing and scheduling evaluated separately.

    \myparagraph{Space overhead}
    The additional resident logic and service adapters occupy approximately 1.8 percentage points of
    V80 LUT capacity for both Helios and MicroBlossom, despite their different decoder implementations.
    Most of this infrastructure is shared across services, so adding another decoder does not
    replicate the entire shell. \autoref{tab:eval-shell-utilization} separates the resident shell cost
    from complete decoder resource usage.

    \takeaway{\textbf{RQ3 takeaway.} \system{} adds negligible time and space overheads relative to
    standalone decoding, while allowing greater resource utilization and enabling multiple logical
    qubits to be processed simultaneously.}

\subsection{Logical Error Rate Under Load}\label{sec:eval-tradeoff}

\myparagraph{RQ4} \emph{Does decoder resource management affect the LER as physical error rate and the number of logical qubits varies?}

\begin{figure}[t!]
        \centering
        \includegraphics[width=\columnwidth]{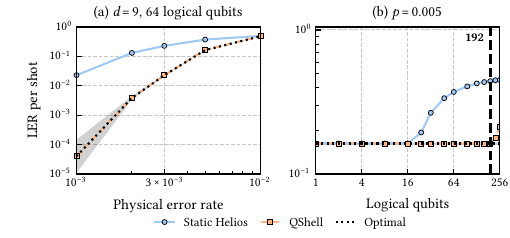}
        \caption{\system{} and Helios LER for (a) fixed workload for varying physical noise and
        (b) increasing workload for a fixed physical noise. LER is scored from each shot's final
        logical parity after correction. Shots dropped at the 9~$\mu$s waiting limit receive no
        correction and remain in the LER denominator.}
        \label{fig:eval-backlog}
    \end{figure}

    \myparagraph{Methodology}
    In \autoref{fig:eval-backlog} we compare Static Helios, \system{}, and Optimal for (a) a fixed number of logical qubits and varying $p$, whereas in (b) we subject the decoders to $p=5\times10^{-3}$ and sweep the number of qubits.
    Static Helios uses a single instance, whereas \system{} uses a resource-fit projection of ten.
    The Optimal run assumes zero decoding time and therefore represents the lower bound on the LER achievable by the selected decoder.
    Experiment details appear in$\S$\ref{app:ler-methodology}.

    \myparagraph{Variable decoding complexity}
        For a fixed code distance and workload, we evaluate how decoding complexity, driven by the physical error rate, affects \system{}'s ability to sustain a low logical error rate. A static Helios deployment cannot handle this workload, whereas \system{} maintains near-ideal LER throughout the sweep (Figure~\ref{fig:eval-backlog} (a)). This follows from using slots, timesharing, and buffering.

    \myparagraph{Dynamic workload}
    For a fixed code distance and physical error rate, we evaluate how a static deployment and \system{} scale as the number of logical qubits to decode increases. Figure~\ref{fig:eval-backlog} (b) shows that a static decoder deployment supports up to 16 logical qubits before time-sharing is exhausted and the logical error rate begins to degrade continuously as workload increases. \system{}, using the time-sharing and slotting mechanism, maintains near-ideal LER at approximately 192 logical qubits, supporting $12\times$ as many as the static baseline.

    \takeaway{\textbf{RQ4 takeaway.} Deploying a single decoder can only support 16 logical qubits with ideal LER, whereas \system{} supports approximately 192 logical qubits with near-ideal LER, a $12\times$ increase with the same hardware.}

\subsection{Buffer Requirements Under Load}\label{sec:eval-routing}

    \myparagraph{RQ5} \emph{How does workload affect required buffering, and when does waiting exceed the decoding budget?}

    \myparagraph{Methodology}
    We study the buffering required when syndrome streams compete for decoder access by measuring p99 decoding latency and backlog as the decoding workload increases (see RQ4). To remove buffer-size restrictions, both Static Helios and \system{} are given an unlimited input queue that retains all incoming work. Thus, we define backlog as the number of jobs still unfinished after 900~$\mu$s of arrivals, translating to 900 measurement rounds (details in $\S$\ref{app:queueing-methodology}). This directly exposes the resulting accumulation and the delay it incurs, before the sub-threshold buffering limits from $\S$\ref{sec:design-buffering} are applied.

\begin{figure}[t!]
            \centering
            \includegraphics[width=\columnwidth]{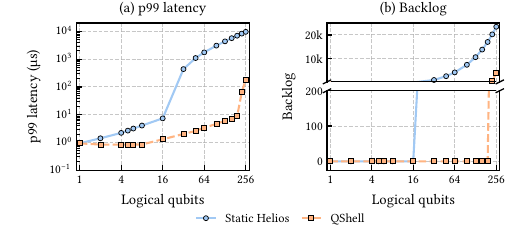}
            \caption{Modeled (a) p99 decoding-job latency and (b) unfinished jobs after 900~$\mu$s of
            arrivals with unlimited buffering. The backlog axis is split, and lower values are better.}
            \label{fig:eval-routing-fallback}
        \end{figure}

    \myparagraph{Latency}
    As more logical qubits produce syndromes, the static decoder spends an increasing fraction of
    its time processing earlier inputs, making new jobs wait before decoding can begin
    (\autoref{fig:eval-routing-fallback}, left). \system{} distributes this work across available
    decoders. At 192 logical qubits, the modeled p99 latency per nine-round job is approximately
    8.7~$\mu$s with \system{} compared to 7~ms under static allocation. At 256 logical qubits,
    both configurations are overloaded, but p99 latency is approximately $50\times$ lower with
    \system{}.

    \myparagraph{Backlog}
    The same capacity difference determines how much work remains unfinished while syndrome production
    continues (\autoref{fig:eval-routing-fallback}, right). At 64 logical qubits, static allocation
    leaves 4251 jobs unfinished compared to 0 with \system{}, showing that additional services
    reduce the rate at which work accumulates but cannot prevent backlog when demand exceeds their
    combined processing capacity.

    \myparagraph{Buffer sizing}
    For a finite workload, the sub-threshold buffer size required to avoid congestion is determined jointly by peak waiting-queue occupancy and the decoding budget, whereas the decoding budget determines which records are invalidated. The backlog count in \autoref{fig:eval-routing-fallback} also includes syndromes still being decoded at the end of the arrival interval. Under sustained overload, queued work continues to grow, and no finite buffer can compensate for insufficient decoder capacity. Compared to Static Helios, \system{} requires an $12\times$ larger sub-threshold buffer to support time-sharing and slotting.

    \takeaway{\textbf{RQ5 takeaway.} A sub-threshold buffer must be able to absorb at least 192 syndromes since further increases exceed the available decoding budget. Sustained overlead thus requires additional decoders rather than a larger buffer alone.}

\subsection{Deployment Automation}\label{sec:eval-automation}

    \myparagraph{RQ6} \emph{Which steps does \system{} automate or leave unchanged?}

    \myparagraph{Methodology}
    \looseness=-1
    We compare manual deployment and \system{} when compiling a new bitstream,
    loading a cached bitstream, reusing a running image, and installing a syndrome route. We separate
    operator workflow time from FPGA operations.

    \myparagraph{Results}
    \system{} makes the common case fast by precompiling well-known decoders
    (\autoref{tab:eval-automation}). Loading one of these cached images automates setup but still
    requires partial reconfiguration. Reusing a running service takes 7~$\mu$s and
    installing a route takes 4~$\mu$s, allowing new streams to use existing decoder capacity without
    reconfiguration. New decoders added for the first time still require hours of compilation, which
    \system{} leaves unchanged.

    \takeaway{\textbf{RQ6 takeaway.} For common decoders, \system{} automates deployment and
    speeds up setup through service reuse (7~$\mu$s) and route installation (4~$\mu$s).}

\section{Related Work}

\system{} builds on real-time decoder implementations and FPGA resource-management systems,
providing interfaces and scheduling to manage decoders as shared services.
  \begin{table}[t!]
        \centering
        \caption{Time required to deploy and manage decoders manually or through \system{}.
        Compilation takes the same time in both cases.}
        \label{tab:eval-automation}
        \small
        \setlength{\tabcolsep}{4pt}
        \begin{tabular}{@{}llll@{}}
            \toprule
            Scenario & Manual/static & \system{} & Impact \\
            \midrule
            Compile new decoder & hours & hours & \noimpact{} \\
            Load cached image & manual & automated & \yesimpact{} \\
            Reuse running service & unsupported & 7~$\mu$s & \yesimpact{} \\
            Install route & unsupported & 4~$\mu$s & \yesimpact{} \\
            \bottomrule
        \end{tabular}
    \end{table}

\myparagraph{Real-time decoders}
Hardware implementations accelerate Union-Find decoding~\cite{liyanage_scalable_2023,das_afs_2022},
exact \acrshort{mwpm}~\cite{microblossom}, and decoding of qLDPC
codes~\cite{relaybp,maurer_real-time_2025,zhou_vegapunk_2025}, with commercial systems targetting
real-time QEC~\cite{barber2025realtime,ibm2025qdc,nvidia2026cudaqqec}. Adaptive and windowed
schemes change how syndrome history is processed~\cite{mishima_adaptive_2026,skoric2023parallel},
and HetEC and HetArch explore heterogeneous codes and hardware
architectures~\cite{stein_hetec_2025,stein_hetarch_2023}. These efforts improve decoding algorithms
and their execution, while \system{} provides a service interface through which operators can
allocate and share compatible implementations.

\myparagraph{QEC systems and resource management}
DecoNet supports lattice-surgery decoding across networked
FPGAs~\cite{liyanage_network-integrated_2025}, while Lego targets dynamic
circuits~\cite{wu_lego_nodate}. Integrated control systems and resource-estimation studies examine
how classical processing and quantum operations jointly affect
execution~\cite{liu_scalable_2026,leblond_realistic_2024}. Elastic decoder scheduling manages
changing classical processing demand~\cite{maurya_managing_2026}, while quantum operating systems
and cloud orchestrators manage QPU workloads~\cite{giortamis_qos_nodate,giortamis_qonductor_2025}.
\system{} provides local decoder-service allocation and communication beneath higher-level
scheduling, leaving lattice-surgery planning and distributed decoding to those systems.
Syndrome streams can also reveal logical operations~\cite{shukla_anticipating_2026}, motivating
control over which endpoints may access each context's records, although timing channels through
shared services remain outside our isolation guarantees.

\myparagraph{FPGA shells and runtimes}
Coyote provides OS abstractions for FPGA memory, communication, and accelerator
management~\cite{coyote,coyote_v2}, while AmorphOS supports sharing and protection among
tenants~\cite{amorphos}. ViTAL and Optimus address cloud FPGA virtualization through a homogeneous
abstraction and a shared-memory hypervisor, respectively~\cite{vital,optimus}. Rosebud provides
an accelerator interface for packet processing~\cite{rosebud}, and $\mu$Shell applies microkernel
principles to FPGA application composition~\cite{ushell}. \system{} builds on Coyote's virtual-FPGA
infrastructure and adds decoder-specific contracts and scheduling checks, so placement accounts
for code, distance, record compatibility, and decoding-path timing.

\section{Conclusion}
We presented \system{}, an FPGA shell and host control plane that manages heterogeneous QEC
decoders as services, allowing operators to share FPGA resources according to workload demand.
The control plane allocates services under timing constraints, while the shell handles syndrome and
correction traffic without per-record host intervention.
Helios and MicroBlossom use the same management interfaces on U280 and V80, with approximately
3\% simulated adapter overhead for Helios \distance{9}. Resource and workload models show how
services and timesharing improve FPGA utilization and reduce backlog.

\myparagraph{Artifact and supplementary material} \system{} will be publicly available. The appendix presents implementation details.

\begin{acks}
This work was funded by the Bavarian State Ministry of Science and the Arts as part of
the Munich Quantum Valley (MQV) initiative, grant number 6090181.
\end{acks}

\bibliographystyle{ACM-Reference-Format}
\bibliography{main}

\appendix
\clearpage
\appendix
\section*{Appendix}
\label{appendix}
This appendix contains additional details on the decoder families and devices \system{} manages,
the prototype configuration, code examples for the operator API, and further evaluation.

\noindent\textbf{Contents}
\begin{itemize}
    \item Decoder families, FPGA devices, prototype configuration, and decoder contracts
    (Appendix~\ref{app:decoder-system-details})
    \item Operator API example (Appendix~\ref{app:operator-api-example})
    \item Helios service characterization (Appendix~\ref{app:helios-measurements})
    \item Overhead measurements and methodology for the queueing and logical-error experiments
    (Appendix~\ref{app:additional-evaluation})
\end{itemize}

\section{Decoder and System Details}
\label{app:decoder-system-details}
Decoder families and FPGA resources constrain service placement and scheduling. We describe these
constraints in $\S$\ref{app:decoder-families} and $\S$\ref{app:devices}, followed by the prototype
configuration ($\S$\ref{app:prototype}) and its decoder contracts ($\S$\ref{app:contracts}).

\subsection{Decoder Families}
\label{app:decoder-families}
\autoref{tab:decoder-families} compares the decoder families discussed in $\S$\ref{sec:bg-qec},
including their timing behavior. When execution time depends on the syndrome input, scheduling
requires an enforceable execution-time bound to meet the decoder's deadline.

\begin{table}[h]
    \centering
    \setlength{\tabcolsep}{3pt}
    \small
    \begin{tabular}{@{}
        L{\dimexpr0.26\columnwidth-\tabcolsep\relax}
        L{\dimexpr0.23\columnwidth-2\tabcolsep\relax}
        L{\dimexpr0.13\columnwidth-2\tabcolsep\relax}
        L{\dimexpr0.18\columnwidth-2\tabcolsep\relax}
        L{\dimexpr0.20\columnwidth-\tabcolsep\relax}@{}}
        \toprule
        \textbf{Family} & \textbf{Real-time impl.} & \textbf{Codes} & \textbf{Accuracy} &
        \textbf{Timing} \\
        \midrule
        Matching (MWPM)
            & Micro\-Blossom~\cite{microblossom}
            & surface & exact & data-dep. \\
        Clustering (UF)
            & Helios~\cite{liyanage_scalable_2023}
            & surface & approx. & data-dep. \\
        Message-passing (BP)
            & Relay-BP~\cite{maurer_real-time_2025}
            & qLDPC & heuristic & iteration-dep. \\
        Predecoder
            & Promatch~\cite{promatch}
            & surface & approx & data-dep. \\
        \bottomrule
    \end{tabular}
    \caption{Decoder families and their real-time implementations. \emph{Timing} states whether
    worst-case latency is fixed by the problem size or varies with the syndrome, which determines
    whether a service can be scheduled within a round deadline.}
    \label{tab:decoder-families}
\end{table}

\myparagraph{Matching}
Exact \acrshort{mwpm} solvers are widely used for surface-code decoding, with execution time
that depends on the syndrome input~\cite{blossom,higgott_sparse_2025}.
MicroBlossom divides the solver between software and a parallel FPGA accelerator to reach
sub-microsecond latency~\cite{microblossom}.

\myparagraph{Clustering}
Union-Find trades accuracy for an almost-linear runtime suited to FPGA
execution~\cite{union_finding}. Helios organizes $O(d^3)$ parallel units into a tree-grid structure
and decodes a round in tens of nanoseconds~\cite{liyanage_scalable_2023}, making it our primary
decoder service for the experiments in $\S$\ref{sec:evaluation}.

\myparagraph{Message-passing}
Belief propagation and its ordered-statistics variants support qLDPC decoding~\cite{bp_osd}.
Relay-BP and its FPGA implementation decode a round in under one microsecond, with the number of
iterations depending on the input~\cite{relaybp,maurer_real-time_2025}. FPGA-tailored variants
trade decoding accuracy against the available iteration budget~\cite{maurya_fpga-tailored_2025}.

\myparagraph{Pre-decoders and neural decoders}
Pre-decoders resolve simple, local errors before passing work to a stronger
decoder~\cite{smith2023predecoder,promatch}, while neural decoders learn to produce corrections
from syndromes~\cite{alphaqubit2}. Both are typically paired with a stronger fallback decoder,
which \system{} represents as a second service on the same route.

\myparagraph{Windowed decoding}
Sliding- and parallel-window decoding divide a qubit's syndrome history into overlapping windows
that independent decoders process concurrently~\cite{sliding_window,parallel_window,skoric2023parallel}.
These approaches allow one logical qubit to generate several concurrent decode contexts.

\subsection{FPGA Device Comparison}
\label{app:devices}
\autoref{tab:devices} compares the fabric capacity and onboard processors of the Alveo cards used
in $\S$\ref{sec:evaluation}, since both constrain decoder placement. We use AMD's nominal device
specifications~\cite{amd_u280,amd_v80}, listing block RAM and UltraRAM
separately from external HBM and DDR memory.

\begin{table}[h]
    \centering
    \setlength{\tabcolsep}{5pt}
    \normalsize
    \begin{tabular}{@{}lll@{}}
        \toprule
        & \textbf{Alveo U280} & \textbf{Alveo V80} \\
        \midrule
        Family              & UltraScale+        & Versal HBM \\
        LUTs                & 1.304~M            & 2.6~M \\
        Block RAM           & 70.9~Mb            & 132~Mb \\
        UltraRAM            & 270~Mb             & 541~Mb \\
        Hard processor      & none               & Arm cores \\
        Evaluated distances & \distance{3}       & \distance{3}, \distance{9} \\
        Onboard hybrid services & no             & yes \\
        \bottomrule
    \end{tabular}
    \caption{FPGA resources that constrain decoder placement. Fabric capacity limits decoder size,
    while onboard processors execute the software in onboard hybrid services.}
    \label{tab:devices}
\end{table}

The evaluation uses \distance{3} services on both cards and \distance{9} services on V80
(\autoref{tab:helios-resource-usage}). MicroBlossom's host-driven variant uses software on the host,
while its onboard variant requires an Arm core and is restricted to V80. The decoder catalog records
the FPGA and processor requirements of each image so that the control plane can select a compatible variant.

\subsection{Prototype Details}
\label{app:prototype}
We implement \system{} for U280 and V80 FPGAs using SystemVerilog for the shell and C++ for the host
runtime, building on Coyote's FPGA infrastructure~\cite{coyote,coyote_v2}. We integrate
Helios~\cite{liyanage_scalable_2023} and MicroBlossom~\cite{microblossom} through decoder wrappers
and port MicroBlossom's software components to the onboard co-processor.

\myparagraph{Coyote integration}
We use Coyote's \acs{vfpga} partitions and \ac{pr} support for decoder slots, extending its standard
streams with a peer stream and a co-processor stream. The peer stream uses Aurora and its variants
for communication, allowing other suitable protocols to be added without changing decoder services.
We modify Coyote to expose co-processor streams to decoder slots through request and response
queues accessed through MMIO by onboard R5 firmware.

\myparagraph{Host runtime}
The C++ runtime uses Coyote's driver and host API to load decoder images and access shell
control registers through PCIe MMIO and AXI-Lite. Through these interfaces, the runtime prepares contexts,
installs routes and queue limits, and requests counter snapshots, while DMA transfers records
for tests and host-driven execution.

\myparagraph{Helios integration}
We connect Helios~\cite{liyanage_scalable_2023} through an adapter that buffers request records,
extracts native command and measurement bytes, and repacks them for the decoder's input stream.
The return adapter packages native corrections with the metadata needed for shell validation,
keeping decoder-specific formatting inside the service boundary. We also modify the original
Verilog to fix correctness issues and improve timing.

\myparagraph{MicroBlossom integration}
We adapt MicroBlossom's accelerator~\cite{microblossom}, generated with SpinalHDL, to the service
interface, including graph-specific packaging and timing-related RTL changes. The host-driven
variant runs the Rust primal algorithm on the host and exchanges accelerator commands through PCIe,
while the onboard variant runs C firmware on the V80's R5 processor. The latter receives complete
decode requests through co-processor queues and performs fine-grained accelerator operations through
local MMIO, keeping request processing and correction return on the device.

{
\newcommand{\myfontsizealgorithms}{\fontsize{8}{8}\selectfont}
\LinesNumbered
\setlength{\parskip}{0pt}
\begin{algorithm}[t]
\myfontsizealgorithms
\SetAlgoLined
\SetArgSty{textnormal}
\SetKwProg{Fn}{Function}{:}{}
\SetKwFunction{LoadedServices}{LoadedServices}
\SetKwFunction{PlaceableArtifacts}{PlaceableArtifacts}
\SetKwFunction{Rank}{Rank}
\SetKwFunction{ComposePath}{ComposePath}
\SetKwFunction{LoadService}{LoadService}
\SetKwFunction{InstallCapability}{InstallCapability}
\newcommand\mycommfont[1]{\fontsize{8}{8}\textcolor{codegreen}{#1}}
\SetCommentSty{mycommfont}
\SetNoFillComment

\underline{{\bf load\_decoder($req$, $ctx$, $src$, $corr$, $t_{budget}$)}} \\
\Begin{
    \uIf{$\mathrm{src.schema} \not\sim \mathrm{req.syndrome} \lor \mathrm{corr.schema} \not\sim \mathrm{req.correction}$}{
        \Return \textsc{Reject}\;
    }

    $C \gets {}$\LoadedServices{req} $\cup$ \PlaceableArtifacts{req}\;
    $C \gets {}$\Rank{$C$} \tcp*[r]{reuse first}

    \ForEach{$c \in C$}{
        \uIf{$c$ is incompatible or lacks a required timesharing contract}{
            \textbf{continue}\;
        }

        $\mathrm{path} \gets {}$\ComposePath{src, ctx, $c$, corr}\;
        \uIf{$T_{\mathrm{QShell}}(\mathrm{path}) \geq t_{budget}$ or a required timing bound is missing}{
            \textbf{continue}\;
        }

        \uIf{$c$ is a cached artifact}{
            $s \gets {}$\LoadService{$c$}\;
        }
        \Else{
            $s \gets c$\;
        }

        \Return \InstallCapability{ctx, src, $s$, corr, path}\;
    }

    \Return \textsc{Reject}\;
}

\caption{\system{} decoder placement and reuse.}
\label{alg:deadline-aware-provisioning}
\end{algorithm}
}

\subsection{Decoder Contracts of the Prototype Services}
\label{app:contracts}

\begin{table}[t]
    \centering
    \footnotesize
    \renewcommand{\arraystretch}{1.0}
    \setlength{\tabcolsep}{3pt}
    \caption{Decoder contract fields used for registration, placement, and scheduling.}
    \label{tab:decoder-manifest}
    \begin{tabular}{@{}L{0.28\columnwidth}L{0.68\columnwidth}@{}}
        \toprule
        Field & Contents \\
        \midrule
        Compatibility & Code family, size, decoder class \\
        Placement & FPGA target, slot class, artifact ID \\
        Resources & LUTs, registers, memory, DSPs \\
        Auxiliary & Processor and runtime requirements \\
        Record formats & Schemas and payload limits \\
        Sharing & Context model, stream and queue limits \\
        Lifecycle & Control commands and reset behavior \\
        Timing & Clock, latency bound, service rate \\
        \bottomrule
    \end{tabular}
\end{table}

\autoref{tab:decoder-manifest} lists the contract fields used to register and schedule decoder
services, and \autoref{tab:contracts} compares their values for Helios and MicroBlossom. The
contracts describe each service's decoder family, placement constraints, processor requirements,
and timing model. Both services expose the same syndrome, correction, and control interfaces,
allowing the control plane and shell to manage them through the same operations.

\begin{table}[h]
    \centering
    \setlength{\tabcolsep}{3pt}
    \normalsize
    \begin{tabular}{@{}
        L{\dimexpr0.32\columnwidth-\tabcolsep\relax}
        L{\dimexpr0.31\columnwidth-2\tabcolsep\relax}
        L{\dimexpr0.37\columnwidth-\tabcolsep\relax}@{}}
        \toprule
        \textbf{Contract field} & \textbf{Helios} & \textbf{MicroBlossom} \\
        \midrule
        Decoder family      & Clustering (UF)      & Matching (MWPM) \\
        Code family         & surface              & surface \\
        Distances & 3, 9 & 3, 9 \\
        FPGA targets        & U280, V80            & U280, V80 \\
        Service kind        & FPGA-only            & FPGA and software \\
        Auxiliary resource  & none                 & Host or onboard Arm core \\
        Timing contract     & decoder $+$ interface & software $+$ accelerator \\
        Stream/control ABI  & \system{} canonical  & \system{} canonical \\
        \bottomrule
    \end{tabular}
    \caption{Contracts of the evaluated services. Both families use \distance{3} on U280 and V80
    and \distance{9} on V80. MicroBlossom's onboard variant exclusively binds an Arm core on V80,
    while its host-driven variant uses host software.}
    \label{tab:contracts}
\end{table}

\section{Operator API Example}
\label{app:operator-api-example}
In Listing~\ref{listing:operator-api-example}, the operator registers two decoder images, loads a
primary and a fallback service, and installs a route after checking its deadline. The listing uses
the class methods from \autoref{tab:operator-api}, with illustrative arguments and object
initialization and error handling omitted.
Operators complete setup before sending syndrome records.

\begin{lstlisting}[
    float=htbp,
    frame=lines,
    basicstyle=\ttfamily\footnotesize,
    linewidth=\columnwidth,
    breaklines=true,
    breakindent=1em,
    keepspaces=true,
    caption={Example operator workflow. The operator registers decoder artifacts, loads services,
    admits a route, and installs a fallback before QEC rounds use the path.},
    label={listing:operator-api-example}]
// Objects of the classes in Table 1
// catalog: decoder_catalog
// driver: control_plane_driver
// executor: admission_executor
// client: control_client

catalog.register_artifact(
    primary_contract, primary_bit);
catalog.register_artifact(
    fallback_contract, fallback_bit);

auto primary = driver.load_image(
    primary_image, primary_slot);
auto fallback = driver.load_image(
    fallback_image, fallback_slot);

auto request = qshell::decoder_request();
request.code(qshell::code::surface);
request.distance(21);
request.deadline(1us);

auto route_cap = executor.admit(
    request, syndrome_peer,
    controller_endpoint, primary);
client.install_route_fallback(
    route_cap, fallback);
auto binding = client.read_route_binding(
    route_cap);
\end{lstlisting}

\section{Helios Service Characterization}
\label{app:helios-measurements}
We ported Helios into Coyote to obtain the decoder service used in the \system{} evaluation.
Resource reports guide slot sizing ($\S$\ref{sec:design-fpga-shell}), while the latency comparison
isolates the cost of integrating the service interface ($\S$\ref{sec:eval-overheads}).

\myparagraph{Space usage}
\autoref{tab:helios-resource-usage} lists the reported per-distance footprints. For small
distances, Helios occupies only a few percent of V80 LUTs. Together with the resident shell's
1.70\% LUT cost (\autoref{tab:eval-shell-utilization}), this leaves capacity for several decoder
services per device. LUT usage grows with code distance, increasing the slot size a service
requires.

\section{Additional Evaluation}
\label{app:additional-evaluation}
The following measurements and experiment details support the resource, latency, queueing, and
logical-error results in $\S$\ref{sec:evaluation}.

\subsection{Overhead Measurement Details}
\label{app:overhead-methodology}

\myparagraph{Latency}
We compare native Helios execution with the service adapter using XSim RTL simulations at
250~MHz. The adapter adds 24~ns for \distance{3} and 44~ns for circuit-level \distance{9}.
The baseline includes native interface handling and correction serialization, while the comparison
excludes Coyote's slot interconnect, configured routing and scheduling, PCIe, and peer transport.
The \distance{3} result is projected onto both boards from the same source. Requests contain
complete circuit-level windows.

\myparagraph{Resources}
For V80 \distance{9}, we estimate a standalone baseline by subtracting resident service and
adapter logic from the routed design, retaining Coyote and the native decoder interface. This
attributes about 1.8 percentage points of LUT capacity to \system{} for both decoder families.

\subsection{Queueing Experiment Methodology}
\label{app:queueing-methodology}

Each patch submits one nine-round job every 9~$\mu$s over a 900~$\mu$s arrival interval.
Both policies start with empty, unlimited queues and retain every job. We compute nearest-rank
p99 arrival-to-completion latency across all jobs, including those completed after arrivals stop,
and count unfinished jobs at 900~$\mu$s as backlog. Static uses one decoder and \system{} uses
ten projected services, with input-dependent execution times from Helios \distance{9} kernel
counters at $p=5\times10^{-3}$. Each service processes one job at a time. As in the LER experiment,
input and output handling are idealized to isolate decoder capacity, with the timing assumptions
described in $\S$\ref{app:ler-methodology}.

\subsection{Logical Error Rate Methodology}
\label{app:ler-methodology}

\myparagraph{Physical-error sweep}
We utilize Stim 1.16 \cite{stim_gidney} to generate a rotated surface code memory-Z circuit with \distance{9} and nine measurement rounds,
and utilize qLDPC 0.3.3 \cite{perlin2023_qldpc} to apply the SI1000NoiseModel \cite{si1000_error_model} on the generated circuit. We simulate the Helios
Verilog in Verilator using 50,000 shots each for varying physical-error rates in the range $p \in [10^{-3}, 10^{-2}]$.

\myparagraph{Decoder configuration}
We adapt Helios to retain each shot's complete detector history, using uniform edge weights of
two. We validate elementary error cases and check each sampled correction against its projected
syndrome.

\myparagraph{Capacity model}
Each logical qubit submits an independent nine-round memory shot every 9~$\mu$s, while physical
measurements repeat every 1~$\mu$s. All policies receive the same shots in the same burst order
and use the same observation interval at each qubit count. Static uses one native decoder and
\system{} uses ten projected instances. The Optimal baseline uses the same algorithm with zero
delay and no drops.

Each stream has an unlimited input queue and a fixed service assignment. The service selects
queued shots in round-robin order and processes one at a time without preemption. Waiting shots
expire 9~$\mu$s after arrival, with execution allowed to start exactly at the limit. Shots still
waiting are dropped, while active shots can finish afterward.
Unlike the queueing experiment, this experiment applies expiry to waiting inputs.

\myparagraph{Service timing}
Both load experiments use each shot's RTL kernel counter at a 4~ns clock to determine its
execution time. Transfer, initialization, and correction readout are assumed negligible or
overlapped for both Static and \system{}, so the model estimates decoder compute capacity.
Native byte-protocol and wrapper overheads are outside this model.

\myparagraph{Final-outcome scoring and statistics}
A shot fails when its final raw logical-Z parity XOR the applied correction equals one. Accepted
shots use their RTL correction, while dropped shots receive no correction and remain in the LER
denominator. We finish decoding accepted shots after destructive readout without adding quantum
noise and count unfinished jobs separately from logical failures.

The shaded band in Figure~\ref{fig:eval-backlog} shows 95\% Wilson confidence intervals for the
Optimal decoder-only baseline.

\end{document}